\documentclass[twocolumn]{aastex701}
\usepackage{amsmath}
\usepackage{xcolor}
\usepackage{ulem}

\definecolor{dred}{rgb}{0.8,0.0,0.0}
\accepted{December 21, 2026}
\submitjournal{The Astrophysical Journal}

\usepackage{subcaption}
\usepackage{graphicx}
\usepackage{booktabs}
\usepackage{caption}
\usepackage{cleveref}

\begin{document}

\title{Complex Structure of the Broad-Line Region in NGC 4151 Revealed by Optical Line-Profile Variability and Its Implications for the X-ray Fe K$\alpha $ Emission}

\author[orcid=0000-0000-0000-0000, sname='Hirata', gname='Yuma']{Yuma Hirata}
\affiliation{Department of Physics, Tokyo University of Science, 1-3 Kagurazaka, Shinjuku-ku, Tokyo 162-8601, Japan}
\email[show]{1224539@ed.tus.ac.jp}  

\author[orcid=0000-0002-2933-048X,sname='Minezaki', gname='Takeo']{Takeo Minezaki}
\affiliation{Institute of Astronomy, Graduate School of Science, the University of Tokyo, 2-21-1 Osawa, Mitaka-shi, Tokyo, 181-0015, Japan}
\email[show]{minezaki@ioa.s.u-tokyo.ac.jp}  

\author[orcid=0000-0003-2907-0902,sname='Matsushita', gname='Kyoko']{Kyoko Matsushita}
\affiliation{Department of Physics, Tokyo University of Science, 1-3 Kagurazaka, Shinjuku-ku, Tokyo 162-8601, Japan}
\email{matusita@rs.tus.ac.jp}  

\author[orcid=0000-0001-7773-9266,sname='Kobayashi', gname='Shogo']{Shogo B. Kobayashi}
\affiliation{Department of Physics, Rikkyo University, 3-34-1 Nishi Ikebukuro, Toshima-ku, Tokyo 171-8501, Japan}
\affiliation{Department of Physics, Tokyo University of Science, 1-3 Kagurazaka, Shinjuku-ku, Tokyo 162-8601, Japan}
\email{shogo.kobayashi@rikkyo.ac.jp}  

\author[orcid=0000-0000-0000-0000,sname='Zhao', gname='Guangyuan']{Guangyuan Zhao}
\affiliation{Department of Physics, Tokyo University of Science, 1-3 Kagurazaka, Shinjuku-ku, Tokyo 162-8601, Japan}
\email{1224531@ed.tus.ac.jp}  

\author[orcid=0000-0002-7419-2629,sname='Iwamuro', gname='Fumihide']{Fumihide Iwamuro}
\affiliation{Department of Astronomy, Kyoto University, Kyoto 606-8502, Japan}
\email{iwamuro@kusastro.kyoto-u.ac.jp}  

\author[sname='Saito', gname='Tomoki']{Tomoki Saito}
\affiliation{Kashima Space Technology Center,
National Institute of Information and Communications Technology,
893-1 Hirai, Kashima-shi, Ibaraki 314-8501, Japan}
\affiliation{Nishi-Harima Astronomical Observatory, 
Centre for Astronomy, University of Hyogo,
407-2 Nishigaichi, Sayo-cho, Sayo-gun, Hyogo 679-5313, Japan}
\email{tom.saito@gmail.com}  

\author[sname='Saita', gname='Tomokatsu']{Tomokatsu Saita}
\affiliation{Department of Astronomy, Graduate School of Science, The University of Tokyo,
7-3-1 Hongo, Bunkyo-ku, Tokyo 113-0033, Japan}
\email{tomo-6323bluesai@g.ecc.u-tokyo.ac.jp}  

\author[orcid=0000-0001-6401-723X,sname='Sameshima', gname='Hiroaki']{Hiroaki Sameshima}
\affiliation{Institute of Astronomy, Graduate School of Science, the University of Tokyo, 2-21-1 Osawa, Mitaka-shi, Tokyo, 181-0015, Japan}
\email{hsameshima@ioa.s.u-tokyo.ac.jp}  

\author[orcid=0000-0001-8055-7113, sname='Fukushima', gname='Kotaro']{Kotaro Fukushima}
\affiliation{Department of Physics, Tokyo University of Science, 1-3 Kagurazaka, Shinjuku-ku, Tokyo 162-8601, Japan}
\email{fukushima.kotaro@rs.tus.ac.jp}  

\author[orcid=0000-0001-6020-517X,sname='Noda', gname='Hirofumi']{Hirofumi Noda}
\affiliation{Astronomical Institute, Tohoku University, Aramaki, Aoba-ku, Sendai, Miyagi 980-8578, Japan}
\email{hirofumi.noda@astr.tohoku.ac.jp}

\author[orcid=0000-0001-6402-1415,sname='Kokubo', gname='Mitsuru']{Mitsuru Kokubo}
\affiliation{Department of Liberal Arts, Tokyo University of Technology, 5-23-22 Kamata, Ota-ku, Tokyo 144-8535, Japan}
\affiliation{National Astronomical Observatory of Japan, 2-21-1 Osawa, Mitaka, Tokyo 181-8588, Japan}
\email{kokubomtr@stf.teu.ac.jp}

\author[orcid=0000-0002-6068-8949,sname='Mizukoshi', gname='Shoichiro']{Shoichiro Mizukoshi}
\affiliation{Academia Sinica Institute of Astronomy and Astrophysics (ASIAA), 11F of Astronomy-Mathematics Building, AS/NTU, No. 1, Section 4, 12 Roosevelt Road, Taipei 106319, Taiwan}
\email{smizukoshi@asiaa.sinica.edu.tw}  

\author[orcid=0000-0001-5925-3350,sname='Horiuchi', gname='Takashi']{Takashi Horiuchi}
\affiliation{Graduate School of Science and Engineering, University of Toyama, Gofuku 3190, Toyama 930-8555, Japan}
\affiliation{Institute of Astronomy, Graduate School of Science, the University of Tokyo, 2-21-1 Osawa, Mitaka-shi, Tokyo, 181-0015, Japan}
\email{horiuchi@eng.u-toyama.ac.jp}  

\author[sname='Yo', gname='Yoko']{Yoko Yo}
\affiliation{Department of Astronomy, Graduate School of Science, The University of Tokyo,
7-3-1 Hongo, Bunkyo-ku, Tokyo 113-0033, Japan}
\email{penyoela@g.ecc.u-tokyo.ac.jp}  

\author[sname='Yobiko', gname='Yuto']{ Yuto Yobiko}
\affiliation{Department of Astronomy, Kyoto University, Kyoto 606-8502, Japan}
\email{yobiyuto@kusastro.kyoto-u.ac.jp}  

\author[orcid=0000-0002-9754-3081,sname='Yamada', gname='Satoshi']{Satoshi Yamada}
\affiliation{The Frontier Research Institute for Interdisciplinary Sciences, Tohoku University, Aramaki, Aoba-ku, Sendai, Miyagi 980-8578, Japan}
\affiliation{Astronomical Institute, Tohoku University, Aramaki, Aoba-ku, Sendai, Miyagi 980-8578, Japan}
\email{satoshi.yamada@astr.tohoku.ac.jp}

\begin{abstract}
We conducted ground-based optical spectroscopic monitoring of
the Seyfert galaxy NGC~4151 coordinated with XRISM observations
to characterize variability in the flux and profile
of the broad H$\beta$ emission line and to resolve the structure
of the broad emission-line region (BLR). The obtained spectra
have spectral resolutions higher than that of XRISM/Resolve,
enabling a direct comparison between the optical broad-line profiles
and the X-ray Fe~K$\alpha$ emission. The broad H$\beta$ emission line
exhibits an asymmetric profile with a central peak
with blue- and red-shifted shoulders at velocities of
approximately $\pm2000~\mathrm{km~s^{-1}}$. We find flux variations
across the line profile synchronized with the optical
continuum variations on short timescales, indicating a reverberation
response, while the blue-shifted shoulder shows a significant long-term
decrease, which is accompanied by changes in the line profile.
These results suggest that the BLR in NGC~4151 has a multi-component
structure. We consider a two-component picture in which the broad
H$\beta$ line is composed of a central, single-peaked component
arising from a virialized gas region and a double-peaked component
originating from a more compact, disk-like structure.
XRISM observations have shown that the velocity width of the
intermediate component of the neutral Fe~K$\alpha$ emission is
comparable to that of the broad H$\beta$ line. Because the overall
width of the broad H$\beta$ line is largely determined by
the double-peaked component, we discuss whether a disk-wind BLR model,
specifically the Failed Radiatively Accelerated Dusty Outflow (FRADO),
can account for the relatively strong Fe~K$\alpha$ emission from
the X-ray BLR.
\end{abstract}



\section{Introduction} 
Active galactic nuclei (AGNs) are powered by mass accretion
onto supermassive black holes (SMBHs) at the centers of galaxies,
producing intense radiation over a wide range of wavelengths,
from X-rays, ultraviolet (UV) to optical, infrared, and radio wavelengths,
emitted from compact regions surrounding the SMBH.
Correlations between the stellar mass or the velocity dispersion
of the bulge of the host galaxy and the SMBH mass,
which indicate the co-evolution of SMBH growth
and star formation activity in galaxies,
represent one of the most important issues in galaxy evolution
\citep[e.g.,][]{1995ARA&A..33..581K,magorrian1998,ferrarese2000,kormendy2013}.

Broad emission lines observed in the UV to optical spectra
with full widths at half maximum (FWHM)
$\gtrsim 1000\,{\rm km\,s^{-1}}$
are one of the prominent features found in many AGNs.
These emission lines originate from photoionized gas clouds
irradiated by the ionizing radiation from the central engine,
and their large widths are generally interpreted as reflecting
the rapid motions of gas clouds
located in the vicinity of the SMBH.
As such, broad emission lines provide important information
on the gas dynamics and the radiation field
in the central regions of AGNs,
and have been investigated using a variety of observational methods.

Reverberation mapping \citep[RM; e.g.,][]{blandford1982,peterson1993}
has been applied to Seyfert galaxies and quasars
to investigate the spatial structure
of the broad emission-line region (BLR).
This technique measures the time lag between variations 
in the UV-optical continuum emission 
and the broad emission lines, 
which is interpreted as
the light-travel time from the central engine to the BLR.
When combined with the velocity width of the broad emission line,
the distance between the central engine and the BLR
measured by reverberation mapping
provides an important estimate of the mass of the SMBH
\citep[e.g.,][]{1999ApJ...526..579W,peterson2004}.
The correlation between the lag and luminosity
\citep[e.g.,][]{1999ApJ...526..579W,Kaspi2000,Bentz2013}
enables efficient and practical estimates of the SMBH mass
from single-epoch spectra and has been widely applied
to numerous AGNs
\citep[e.g.,][]{1998ApJ...505L..83L,2001MNRAS.327..199M,2006ApJ...641..689V}.
More detailed information on the structure and dynamics of the BLR
has also been explored using different approaches,
including reverberation mapping applied to different velocity bins
of the broad emission lines,
referred to as velocity-resolved reverberation mapping (VRRM),
reconstruction of the BLR response to continuum variations,
and physical modeling of line variability
\citep[e.g.,][]{1994ASPC...69...23H,horne2004,du2016,horne2021,pancoast2014}.

In addition to flux variations of the broad emission lines
that respond to those of the UV--optical continuum,
long-term variations accompanied by changes in the line profiles
have also been observed.
Very broad, double-peaked profiles of Balmer emission lines
have been observed in low-luminosity AGNs and radio galaxies
\citep[e.g.,][]{eracleous1994,eracleous2003,ho2008}.
These profiles are often asymmetric and show long-term
profile variability
\citep[e.g.,][]{storchi-Bergmann2003,schimoia2012,schimoia2017}.
Moreover, such double-peaked broad emission lines
and line-profile variability have also been found in more luminous AGNs,
such as Seyfert galaxies
\citep[e.g.,][]{strateva2003,li2016,storchi-Bergmann2017,ward2024,ward2025}.
The asymmetric double-peaked profiles of broad emission lines
have usually been interpreted as emission from
a Keplerian disk-like BLR
with non-axisymmetric emissivity patterns, such as
hot spots, spiral patterns, elongated or off-centered disks.
Within this framework, line-profile variability has often been
interpreted as being caused by the rotation of such
non-axisymmetric emissivity patterns
or by temporal variations of the emissivity patterns themselves
\citep[e.g.,][]{chen1989_a,chen1989_b,storchi-Bergmann2003,schimoia2012,storchi-Bergmann2017,schimoia2017,ward2024}.

Recent high-resolution X-ray spectroscopy with
the cryogenically cooled microcalorimeter spectrometer Resolve
\citep{2025JATIS..11d2023I}
on the X-ray Imaging and Spectroscopy Mission
\citep[XRISM;][]{2025PASJ...77S...1T}
has opened a new window for investigating
the structure of the BLR.
The fluorescent iron K$\alpha$ line at 6.4~keV
(hereafter the neutral Fe~K$\alpha$)
is the most prominent emission line in the hard X-ray spectra of AGNs.
It provides a unique probe of the mass distribution
in the vicinity of the SMBH,
because it is emitted at nearly the same energy
from gas in a wide range of physical conditions,
irrespective of the ionization state or the presence of dust,
unless the iron is highly ionized.
The unprecedented energy resolution of Resolve,
$E/\Delta E \approx 1420$ at 6.4~keV,
corresponding to a velocity resolution of
$\sim210~\mathrm{km~s^{-1}}$,
enables detailed studies of the gas dynamics
in the central regions of AGNs.

NGC~4151 is a bright nearby Seyfert galaxy and was observed with XRISM five times during the performance verification (PV) phase between 2023 December and 2024 June, followed by nine observations in Cycle 1 in 2024 December.
\citet{xrism2024} analyzed the data
obtained in 2023 December and reported that
the neutral Fe~K$\alpha$ emission line can be
decomposed into multiple components.
They indicated that the component with an intermediate velocity width
is associated with the innermost optical BLR, 
or an ``X-ray BLR''.
These results suggest the importance of detailed optical 
spectroscopic studies
for further constraining the structure of the optical BLR
and its connection to the X-ray BLR.

In this paper, we present the flux and profile variations
of the broad H$\beta$ emission line
based on ground-based optical spectroscopic monitoring observations
of NGC~4151 coordinated with the XRISM X-ray observations.
The structure of the BLR is then investigated using these data,
and implications for the X-ray BLR
inferred from the Fe~K$\alpha$ emission are discussed.
This paper is organized as follows.
Section~2 describes the observations and the data reduction procedures.
Section~3 presents the spectral decomposition procedures
used to extract the broad H$\beta$ emission.
Section~4 presents the broad H$\beta$ emission spectra
and characterizes the flux and profile variations
using various methods.
Section~5 discusses a two-component picture for the BLR
and its implications for the X-ray BLR.
Finally, Section~6 summarizes our results.

\section{Observations \& Data Reduction} \label{sec:style}
\subsection{\rm{KOOLS-IFU}}
We conducted 30 spectroscopic monitoring observations of NGC 4151 from 2023 December to 2024 December using the Kyoto Okayama Optical Low-dispersion Spectrograph with an optical-fiber Integral Field Unit \citep[KOOLS-IFU;][]{matsubayashi2025} mounted on the 3.8-m Seimei Telescope \citep{kurita2020}. We used the VPH495 grism, which provides a wavelength coverage of 430--590 nm, including the H$\beta$ and [\ion{O}{3}] emission lines. The spectral resolution is $\lambda/\Delta \lambda \sim 1500$, slightly exceeding that of XRISM/Resolve around the neutral Fe-K$\alpha$ line.
For each epoch, we obtained twelve 120-second exposures, yielding a total on-source integration time of 24 minutes; however, in some cases the total integration time was reduced due to weather conditions.
Standard data reduction, including bias subtraction, flat-fielding, and wavelength and flux calibration, was performed using KOOLS-IFU pipeline,\footnote{Pipeline available at \url{https://www.kusastro.kyoto-u.ac.jp/~iwamuro/KOOLS/index.html}} and the spectra were extracted using a circular aperture with a diameter of $\phi=6\arcsec$. 
Spectrophotometric calibration was performed using standard stars observed on the same night, and heliocentric velocity corrections were applied to all spectra.

\subsection{\rm{MALLS}}
We conducted nine observations from 2023 December to 2024 July using the Medium And Low-dispersion Long-slit Spectrograph \citep[MALLS; ][]{ozaki2005} mounted on the 2.0-m Nayuta Telescope at the Nishi-Harima Observatory.
We used a grating with 1800 $\rm{l~mm^{-1}}$ and a slit width of 1.2\arcsec.
The observed wavelength range was centered at 486 nm with a total coverage of 50 nm, providing a high spectral resolution of $\lambda/\Delta\lambda \sim 7500$.

For each epoch, we obtained five 300-second exposures, yielding a total on-source integration time of 25 minutes.
Standard data reduction was performed using the PyRAF software \citep{pyraf2012}.
The spectra were extracted over a 2.4\arcsec aperture along the spatial direction.
Spectrophotometric calibration and heliocentric velocity correction were performed 
in the same manner.

\subsection{Secondary Calibration using [\ion{O}{3}] emission line}
Since flux calibration based on spectrophotometric standard stars may be affected by differences in airmass and weather conditions between the target and the standard star, we applied a secondary flux calibration using the narrow [\ion{O}{3}] emission lines present in the spectra.

The narrow emission-line fluxes are expected to remain constant on timescales of $\sim$ year, because the NLR extends over $\sim$ $10^{0}-10^2$ pc, so that light-travel time differences smear out any intrinsic variability, and because the low gas density in the NLR yields long recombination times \citep[][]{peterson2013}.

We first measured the integrated flux of the [\ion{O}{3}]$\lambda$5007 line in each spectrum. Each spectrum was then scaled so that its [\ion{O}{3}] flux matched the median [\ion{O}{3}] flux across all epochs. 
In addition, we performed a wavelength recalibration by determining the centroid of the [\ion{O}{3}]$\lambda$5007 line from the top 25\% of its flux points.
Each spectrum was then shifted in wavelength to align its [\ion{O}{3}] centroid with the average centroid across all epochs.

\begin{figure}[htbp]
  \centering
  \includegraphics[width=1.0\linewidth]{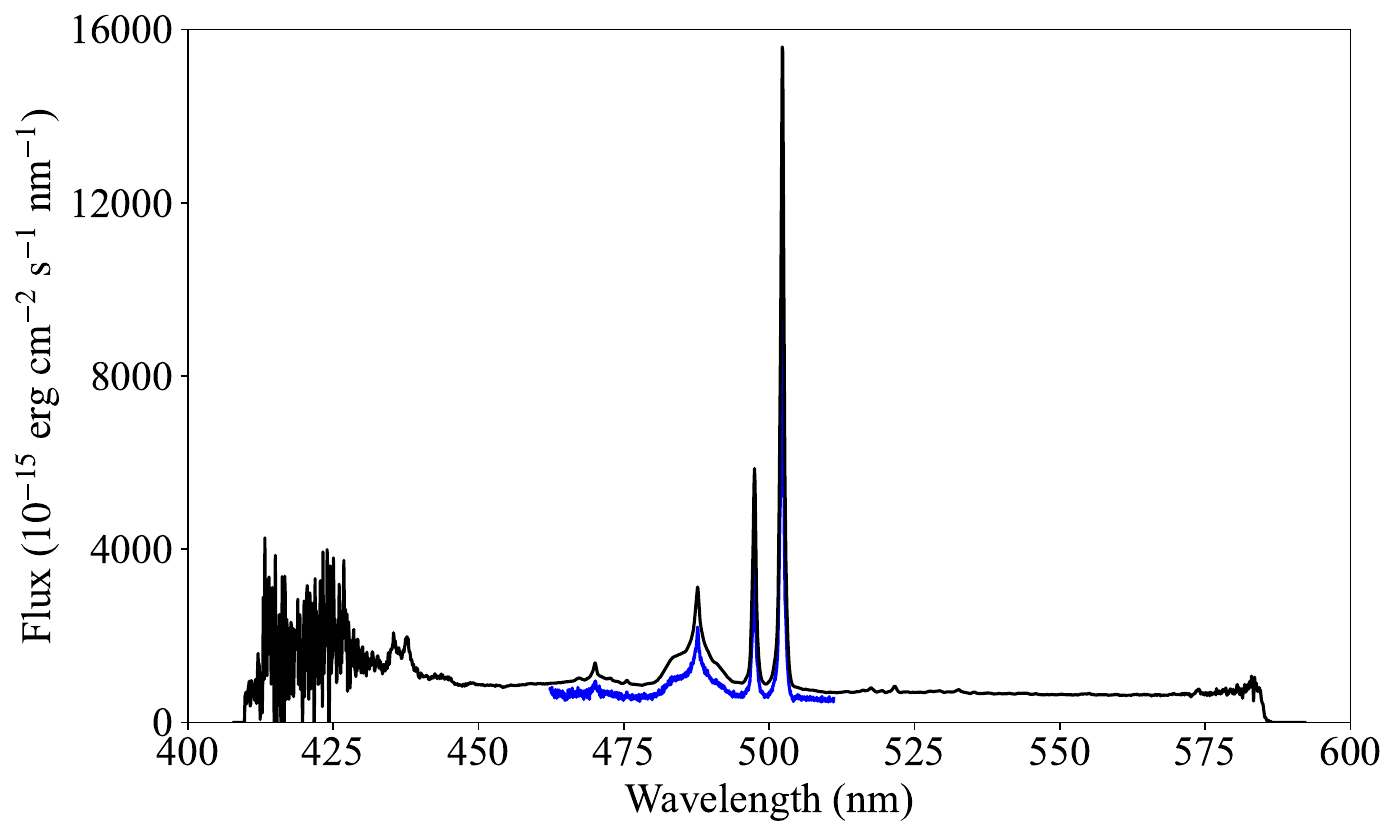}
  \caption{
  The spectra of NGC 4151 observed on 2023 December 25. The black and blue lines show the spectra from KOOLS-IFU on the Seimei Telescope and MALLS on the Nayuta Telescope, respectively.
  }
  \label{fig:optical_spec}
\end{figure}

Figure \ref{fig:optical_spec} shows the optical spectra obtained with
KOOLS-IFU and MALLS in the same observing date after the recalibration. 
Hereafter, wavelengths in the spectra are given in the observer's frame.
Although the spectral resolutions differ, the broad H$\beta$ emission-line profiles are consistent with each other. 
In contrast, the flux ratios between the narrow emission lines and other spectral components, such as the continuum and the broad-line emission, appear to differ. This discrepancy is caused by the difference in aperture size between the KOOLS-IFU and MALLS observations.

NGC 4151 is known to have an extended NLR \citep[e.g., ][]{das2005}.
Since the KOOLS-IFU aperture covers nearly all of the extended NLR,
the flux calibration based on the [\ion{O}{3}]$\lambda$5007 line
is expected to be reliable.
On the other hand, the narrower aperture used for the MALLS spectra
results in a loss of a fraction of the narrow-line flux.
In addition, the position angle of the slit varied between observations,
leading to narrow-line flux losses that vary between epochs.
We will use the KOOLS-IFU data for the variability analysis
of both the emission-line fluxes and profiles,
whereas the MALLS spectra will be used only for the analysis
of the line profiles in this paper.

\section{Spectral Decomposition} \label{sec:style}
\subsection{KOOLS-IFU data}
The observed spectrum of NGC 4151 consists of several emission components, including the accretion-disk continuum, broad and narrow emission lines, and host-galaxy emission.
We decomposed the spectra into these components to isolate the broad H$\beta$ emission line.
For the spectral fitting, we estimated the flux uncertainty by calculating the standard deviation of the flux in line-free continuum regions (530--550 nm) for KOOLS-IFU, and adopted this value as a constant 1$\sigma$ uncertainty for each data point across the entire wavelength range.

\begin{figure*}[htbp]
  \centering
  \begin{subfigure}[t]{0.49\linewidth}
    \centering
    \includegraphics[width=\linewidth]{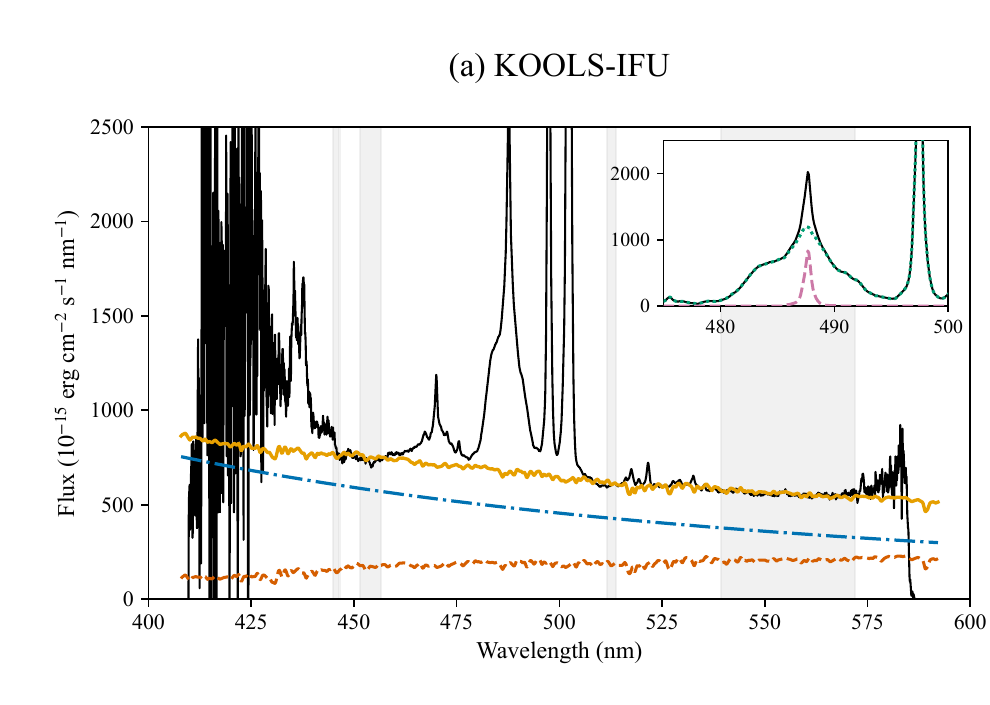}
    \label{fig:fit_decomp_a}
  \end{subfigure}
  \hfill
  \begin{subfigure}[t]{0.49\linewidth}
    \centering
    \includegraphics[width=\linewidth]{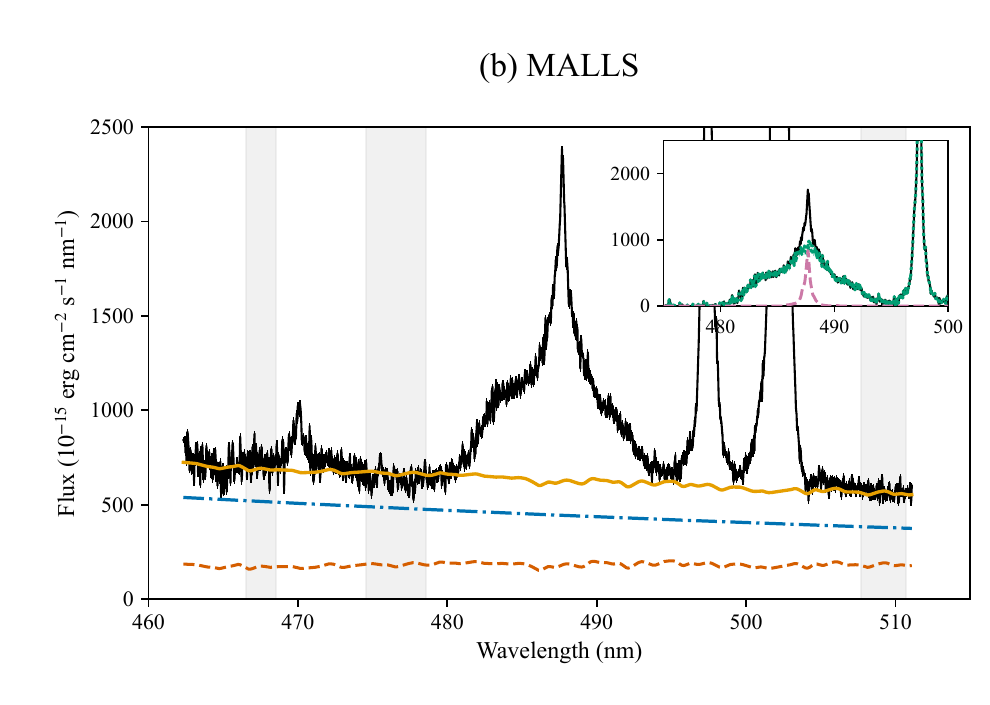}
    \label{fig:fit_decomp_b}
  \end{subfigure}
  \caption{
  Spectral decomposition and model fitting for NGC~4151 observed on 2023 December 25 with KOOLS-IFU (a) and MALLS (b).
The black solid line represents the observed spectrum.
The orange solid line represents the total continuum model,
which is the sum of the best-fit AGN power-law component
(blue dot-dashed line) and the host-galaxy component
(red dashed line).
Gray shaded bands indicate the line-free regions
used for the continuum fitting.
The inset in each panel shows a magnified view
of the H$\beta$ region after continuum subtraction.
Within the inset, 
the magenta dashed line represents the narrow H$\beta$
component derived from the [\ion{O}{3}]$\lambda5007$ profile,
and the green dotted line represents the final broad H$\beta$ component
after subtraction of the narrow-line template.
}
  \label{fig:fit_decomp}
\end{figure*}

First, we modeled the continuum emission using the accretion-disk and host-galaxy components, and subtracted it.
Figure \ref{fig:fit_decomp}a illustrates the continuum fitting.
The accretion-disk component was modeled as a power-law continuum, with the power-law index and flux normalization treated as free parameters.
The host-galaxy component was represented by the 11-Gyr BC03 stellar population synthesis template \citep{bruzual2003}, normalized at 510 nm to the host-galaxy flux of NGC 4151, $F_{gal}=17.6 \times 10^{-15} \mathrm{erg\,cm^{-2}\,s^{-1}\,\text{\AA}^{-1}}$, as estimated by \citet{bentz2009} for an aperture of $5.0\arcsec \times 12.75\arcsec$.
The sum of these two components was fitted to the observed spectra over the line-free regions, as shown in 
Figure \ref{fig:fit_decomp}a.

Next, we subtracted the narrow component of the H$\beta$ emission line.
We assumed that all narrow emission lines share the same profile as the [\ion{O}{3}]$\lambda$5007 line, and constructed the narrow H$\beta$ model by scaling the observed [\ion{O}{3}]$\lambda$5007 profile in both wavelength and flux.
The wavelength scaling was based on the theoretical wavelength ratio between H$\beta$ and [\ion{O}{3}]$\lambda$5007, and any remaining small misalignment of the line center was corrected by applying an additional wavelength shift of +0.02 nm.
The flux scaling factor was estimated to be 0.065 by requiring that the central peak of the broad line profile, after subtraction of the scaled narrow-line model, remained smoothly convex.
This same flux scaling factor was applied to all epochs and was found to be sufficient for a clean subtraction.
The inset of Figure \ref{fig:fit_decomp}a shows an example of the subtraction of the narrow H$\beta$ component.
It demonstrates that the broad H$\beta$ component is successfully isolated by subtracting the narrow-line model from the continuum-subtracted spectrum.

\subsection{MALLS data}
For the spectral fitting, we estimated the flux uncertainty using the same method as for KOOLS-IFU, differing only in the line-free continuum region used (505–510 nm for MALLS).

First, following the method employed for KOOLS-IFU, we modeled the continuum emission using the accretion-disk and host-galaxy components and subtracted it. 
The fitting wavelength range was slightly modified to use three off-line continuum windows defined in the rest frame (465--467, 473--477, 506--509 nm), as shown in Figure \ref{fig:fit_decomp}b.

Next, following the same method as KOOLS-IFU, we subtracted the narrow component of the H$\beta$ emission line. 
The high spectral resolution of MALLS ($\lambda/\Delta\lambda \sim 7500$) enabled accurate subtraction of this narrow component, whose FWHM was measured to be $\approx 260~\mathrm{km~s^{-1}}$ from the [\ion{O}{3}] emission line.
The inset of Figure \ref{fig:fit_decomp}b shows an example of the subtraction of the narrow H$\beta$ component.

\section{Results} \label{sec:results}

\begin{figure*}[htbp]
  \centering
  \includegraphics[width=0.8\linewidth]{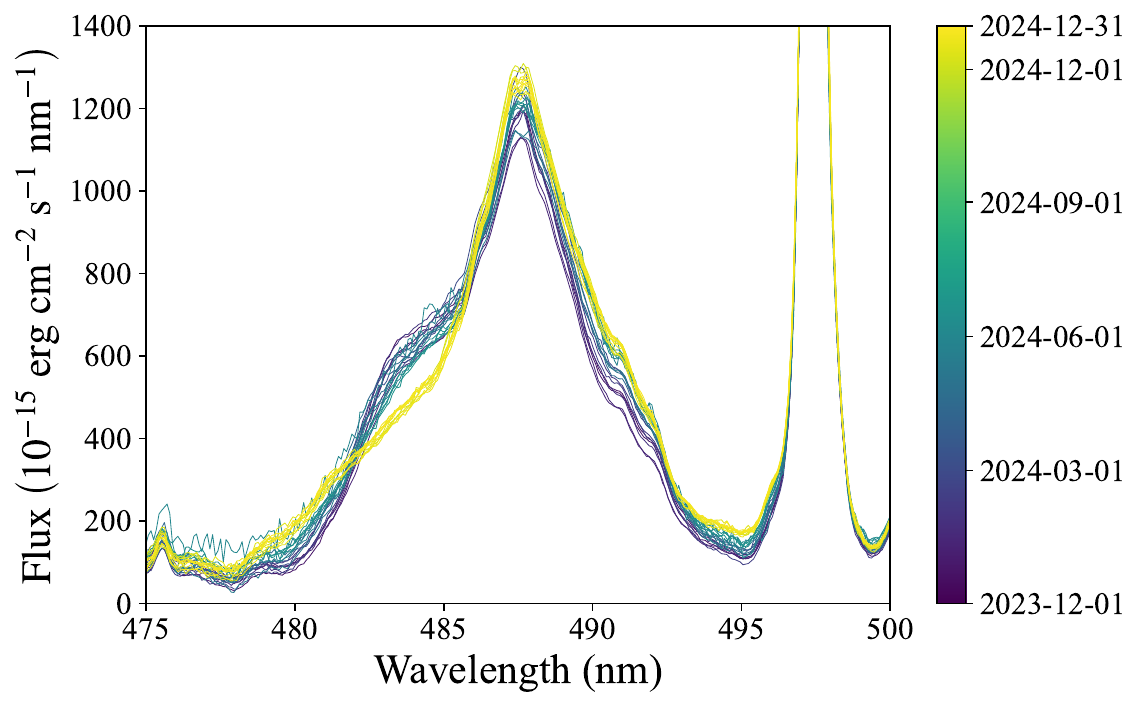}
  \caption{
  Broad H$\beta$ emission-line profiles
  at all observed epochs in NGC~4151
  obtained with KOOLS-IFU.
  Each colored line corresponds to a spectrum
  from a different observation date
  between 2023 December 22 and 2024 December 27,
  as indicated by the color bar on the right.
  }
  \label{fig:Hb_KOOLS}
\end{figure*}

\begin{figure*}[htbp]
  \centering
  \includegraphics[width=0.8\linewidth]{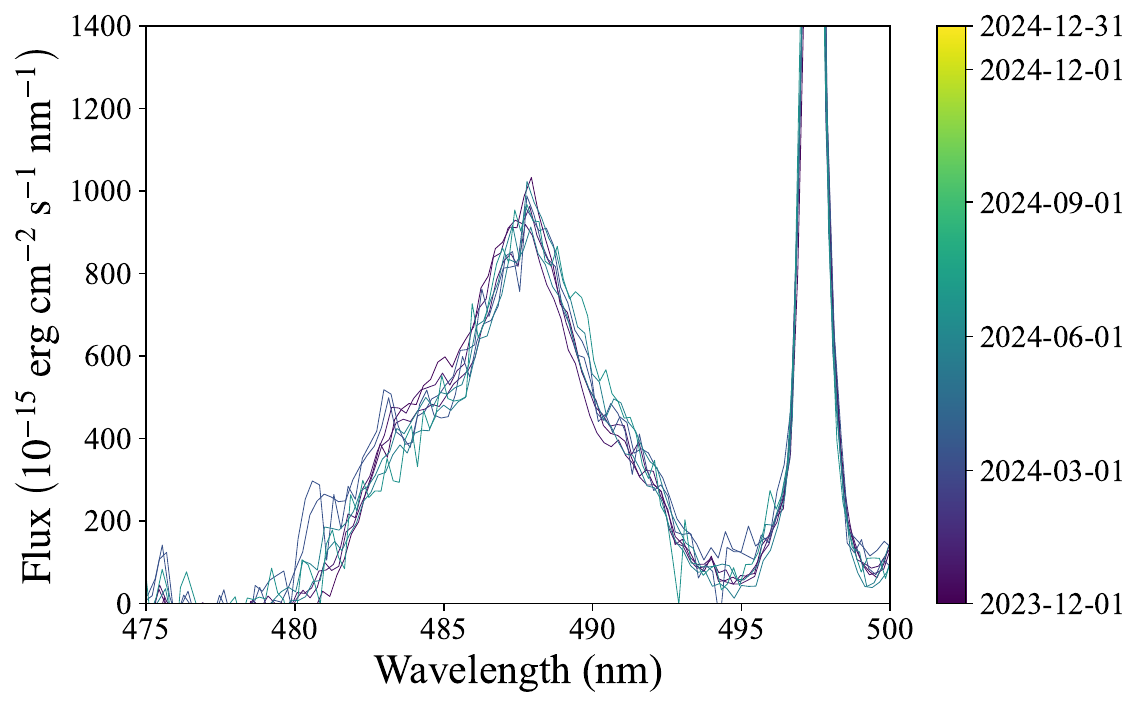}
  \caption{
  Broad H$\beta$ emission-line profiles
  at all observed epochs in NGC~4151
  obtained with MALLS.
  Each colored line corresponds to the profile 
  from a different observation date,
  following the same color code as in Figure~\ref{fig:Hb_KOOLS}.
  }
  \label{fig:Hb_MALLS}
\end{figure*}

Figure~\ref{fig:Hb_KOOLS} and \ref{fig:Hb_MALLS} present the broad H$\beta$ emission-line spectra at all observed epochs obtained with the KOOLS-IFU and the MALLS, respectively.
The spectra clearly show that the broad H$\beta$ profiles have asymmetric and complex shapes. 
The profile is characterized by a central symmetric peak accompanied by shoulder-like features on both the blue- and red-shifted sides.

This complex line profile is found to change significantly over time. 
Although the profiles of the central symmetric peak and the red-shifted shoulder remain apparently constant apart from flux variations,
the line profile of the blue-shifted shoulder shows remarkable changes.
The line flux at wavelengths longer than $\sim 482$\,nm decreases dramatically from June 2024 to December 2024, 
while that at shorter wavelengths increases over the same period. 
Such complex and time-variable broad Balmer-line profiles have also been reported in several previous studies 
\citep[e.g.,][]{sergeev2001, shapovalova2010, storchi-Bergmann2017, chen2023}.

In the following subsections, we examine in detail the flux and line-profile variability of the broad H$\beta$ emission line using the KOOLS-IFU data.

\subsection{Flux Variation of Broad H$\beta$ Line}

\begin{figure}[htbp]
  \centering
  \includegraphics[width=1.0\linewidth]{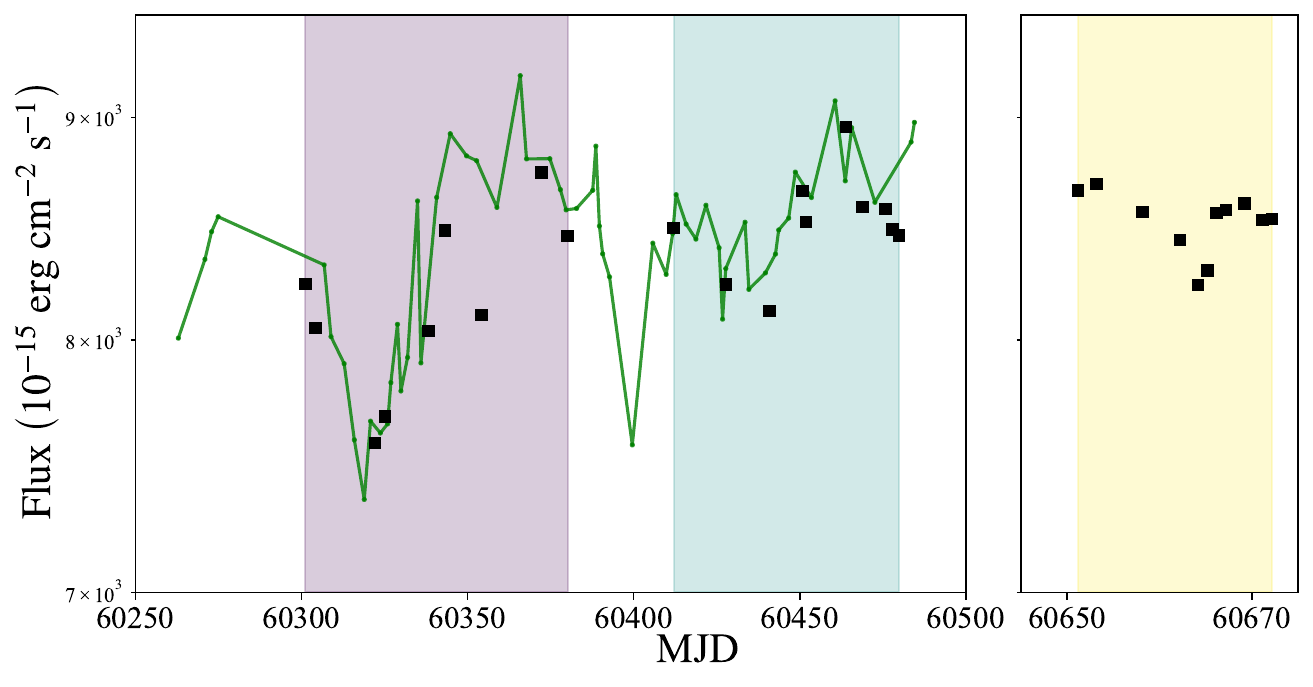}
  \caption{
  Light curve of the total flux of the broad H$\beta$ emission line in NGC~4151.
  The solid black squares represent our data obtained with KOOLS-IFU
  (the error bars are generally smaller than the symbols). The green line with filled dots represents the data from \citet{feng2024} (arbitrarily scaled for clarity). The purple, cyan, and yellow colored bands indicate the observing seasons S1, S2, and S3, respectively, defined for the subsequent analysis.
  }
  \label{fig:comp_feng}
\end{figure}

Figure~\ref{fig:comp_feng} shows the light curve of the total flux of the broad H$\beta$ emission line, and Table~\ref{tab:total-lc} lists the data. 
The total flux was estimated by integrating the broad H$\beta$ profile over the wavelength range 480.68--494.68\,nm, 
which was chosen to be symmetric around the line center and to avoid contamination from the red wing of the [\ion{O}{3}]$\lambda$4959 line 
and from other unidentified emission features in the adjacent regions.

The broad H$\beta$ emission-line flux shows significant variations on timescales of days to a year within our monitoring period, 
as also reported by \citet{feng2024}, whose higher-cadence monitoring partially overlaps with our observing period. 
In Figure~\ref{fig:comp_feng}, we compare our data with those of \citet{feng2024} and find that they agree very well with each other, 
except for small differences in the absolute flux and in the depth of the dip at MJD~$\sim60354$. 
We suggest that these differences arise from the different methods used to compute the total broad H$\beta$ flux. 
\citet{feng2024} measured the flux by fitting a single Gaussian profile to the broad H$\beta$ line, 
whereas the line profile is not well represented by a simple Gaussian, as shown in Figure~\ref{fig:Hb_KOOLS}.

\begin{deluxetable}{cccc}
\tablecaption{Broad-H$\beta$ total light curve
\label{tab:total-lc}}
\tablewidth{0pt}
\tablehead{
\colhead{MJD} & \colhead{Flux} & \colhead{Index} & \colhead{Season}
}
\startdata
60301.19 & 8239 $\pm$ 3  & 1  & S1 \\
60304.18 & 8050 $\pm$ 2  & 2  & S1 \\
60322.20 & 7575 $\pm$ 2  & 3  & S1 \\
60325.18 & 7682 $\pm$ 2  & 4  & S1 \\
60338.21 & 8037 $\pm$ 3  & 5  & S1 \\
60343.20 & 8478 $\pm$ 3  & 6  & S1 \\
60354.23 & 8107 $\pm$ 4  & 7  & S1 \\
60372.20 & 8740 $\pm$ 3  & 8  & S1 \\
60380.13 & 8452 $\pm$ 4  & 9  & S1 \\
60412.03 & 8489 $\pm$ 4  & 10 & S2 \\
60427.86 & 8237 $\pm$ 3  & 11 & S2 \\
60440.96 & 8124 $\pm$ 4  & 12 & S2 \\
60450.89 & 8656 $\pm$ 13 & 13 & S2 \\
60451.89 & 8514 $\pm$ 4  & 14 & S2 \\
60463.89 & 8954 $\pm$ 15 & 15 & S2 \\
60468.91 & 8583 $\pm$ 4  & 16 & S2 \\
60475.89 & 8573 $\pm$ 6  & 17 & S2 \\
60477.88 & 8482 $\pm$ 6  & 18 & S2 \\
60479.90 & 8454 $\pm$ 3  & 19 & S2 \\
60651.19 & 8658 $\pm$ 3  & 20 & S3 \\
60653.17 & 8687 $\pm$ 3  & 21 & S3 \\
60658.18 & 8559 $\pm$ 6  & 22 & S3 \\
60662.20 & 8434 $\pm$ 3  & 23 & S3 \\
60664.18 & 8236 $\pm$ 3  & 24 & S3 \\
60665.18 & 8299 $\pm$ 5  & 25 & S3 \\
60666.16 & 8555 $\pm$ 5  & 26 & S3 \\
60667.19 & 8570 $\pm$ 3  & 27 & S3 \\
60669.19 & 8599 $\pm$ 3  & 28 & S3 \\
60671.18 & 8524 $\pm$ 3  & 29 & S3 \\
60672.21 & 8528 $\pm$ 5  & 30 & S3 \\
\enddata
\tablecomments{
Flux is in units of $10^{-15}~\rm{erg~cm^{-2}~s^{-1}}$.
The flux uncertainties include only statistical errors.
}
\end{deluxetable}

\subsection{Profile Variation of Broad H$\beta$ Line}
\subsubsection{Multi-Gaussian fitting of the line profile}
\begin{figure}[htbp]
  \centering
    \includegraphics[width=1.0\linewidth]{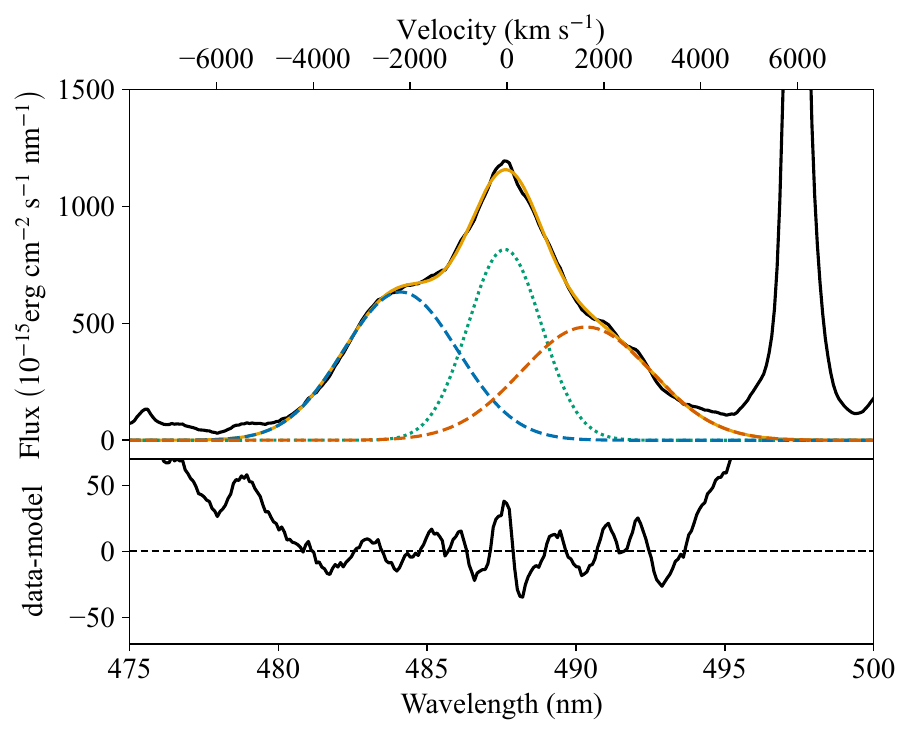}
    \caption{
    Three-Gaussian fitting for the broad H$\beta$ emission line in NGC 4151.
The black solid line in the upper panel represents the observed spectrum
obtained on 2023 December 25 with KOOLS-IFU.
The blue dashed, green dotted, and red dashed lines represent the blue,
central, and red components of the best-fit three-Gaussian model, respectively.
The orange solid line represents the sum of the three components.
The lower panel displays the fitting residuals as a black solid line.
    }
  \label{fig:fit-3gauss}
\end{figure}

To quantitatively characterize the complex structure of the broad H$\beta$ profile and its temporal variation, 
we modeled the line profile using three Gaussian components. 
This model is designed to represent the central symmetric peak as well as the shoulder-like features on both the blue- and red-shifted sides. 
For each Gaussian component, the fitting parameters are the FWHM, the total flux, and the central wavelength.
The fitting was performed in the wavelength range of $480$--$494$ nm. This window was selected to avoid contamination from the [\ion{He}{2}] feature on the blue side and to exclude the [\ion{O}{3}]$\lambda$4959 line and unidentified lines on the red side.
Figure~\ref{fig:fit-3gauss} shows an example of the three-Gaussian fitting of the broad H$\beta$ profile. 
For the velocity representation, we adopted 487.68 nm as the zero point, which corresponds to the central peak of the broad H$\beta$ profile averaged over all observing epochs. This wavelength was derived from the flux-weighted mean wavelength of the data points with fluxes above the 75th percentile within 480--494 nm.
The resulting best-fit parameters are listed in Table~\ref{tab:fit-params}, which also includes the fits to the MALLS spectra.

We find that satisfactory fits are achieved when the central wavelengths of the three Gaussian components are held fixed throughout the observing period. 
Accordingly, we fixed these wavelengths to the values derived from the fit to the spectrum obtained on 2023 December 22, in which the blue- and red-shifted shoulders are clearly visible. 
The resulting central wavelengths of the blue, central, and red components are 484.1, 487.6, and 490.3\,nm, respectively. 
The velocity offsets of the blue and red components relative to the central component are approximately $-2200$ and $+1700~\mathrm{km\,s^{-1}}$, respectively.

\begin{figure}[htbp]
  \centering
    \includegraphics[width=1.0\linewidth]{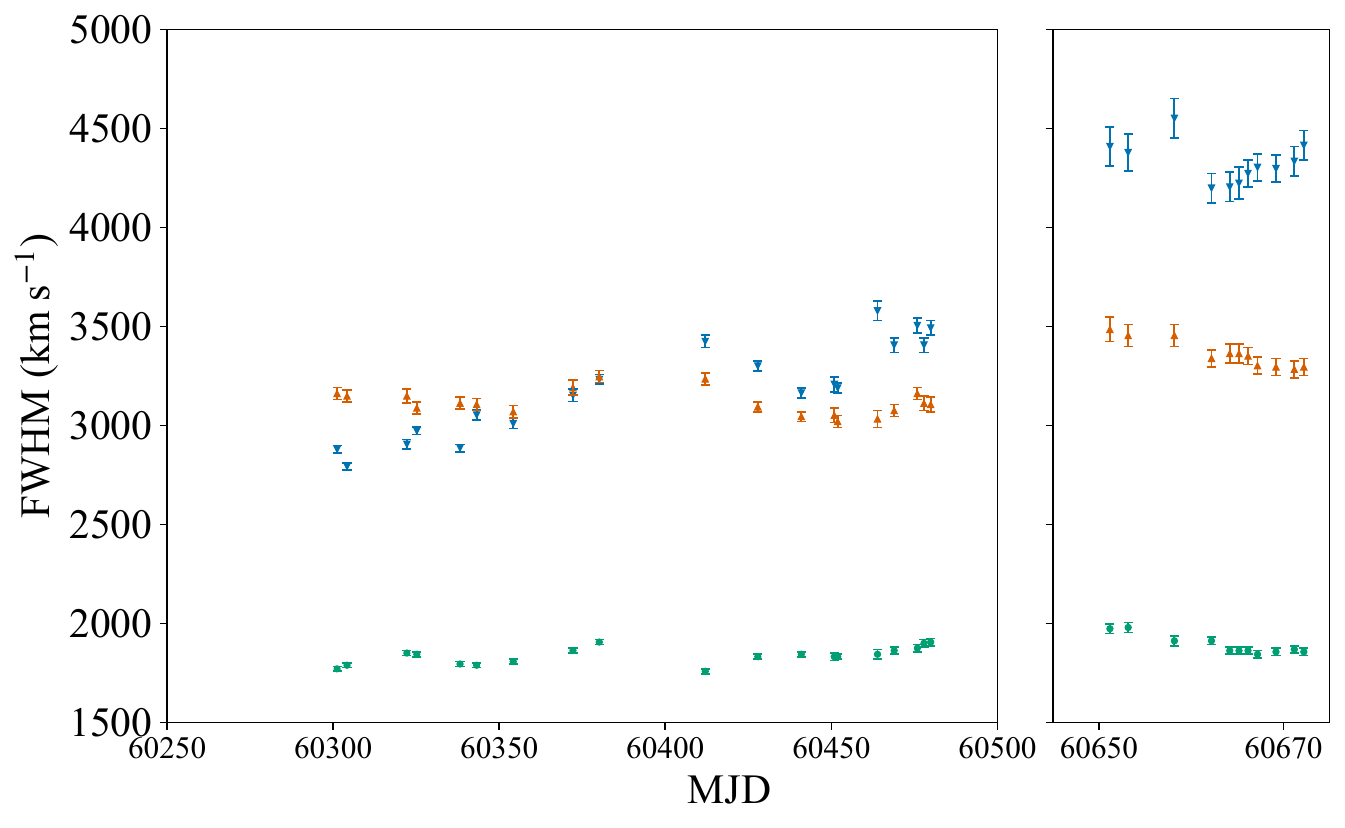}
    \caption{
    Temporal variations of the FWHM of the three Gaussian components
of the broad H$\beta$ emission line.
The blue downward triangles, green circles, and red upward triangles
represent the blue, central, and red components defined in
Figure~\ref{fig:fit-3gauss}, respectively.
Only the data obtained with KOOLS-IFU are shown.
    }
  \label{fig:par-broad-Hb-fwhm}
\end{figure}

Figure~\ref{fig:par-broad-Hb-fwhm} shows the temporal variations of the FWHM of each Gaussian component.
We find that the FWHMs of the red and central components remain nearly constant around $3300$ and $1900~\mathrm{km\,s^{-1}}$, respectively.
In contrast, the blue component exhibits a generally monotonic increasing trend, rising from approximately $2800$ to $4500~\mathrm{km\,s^{-1}}$, which reflects the observed evolution of the blue-shifted shoulder-like feature shown in Figure~\ref{fig:Hb_KOOLS}.

\begin{figure}[htbp]
  \centering
    \includegraphics[width=1.0\linewidth]{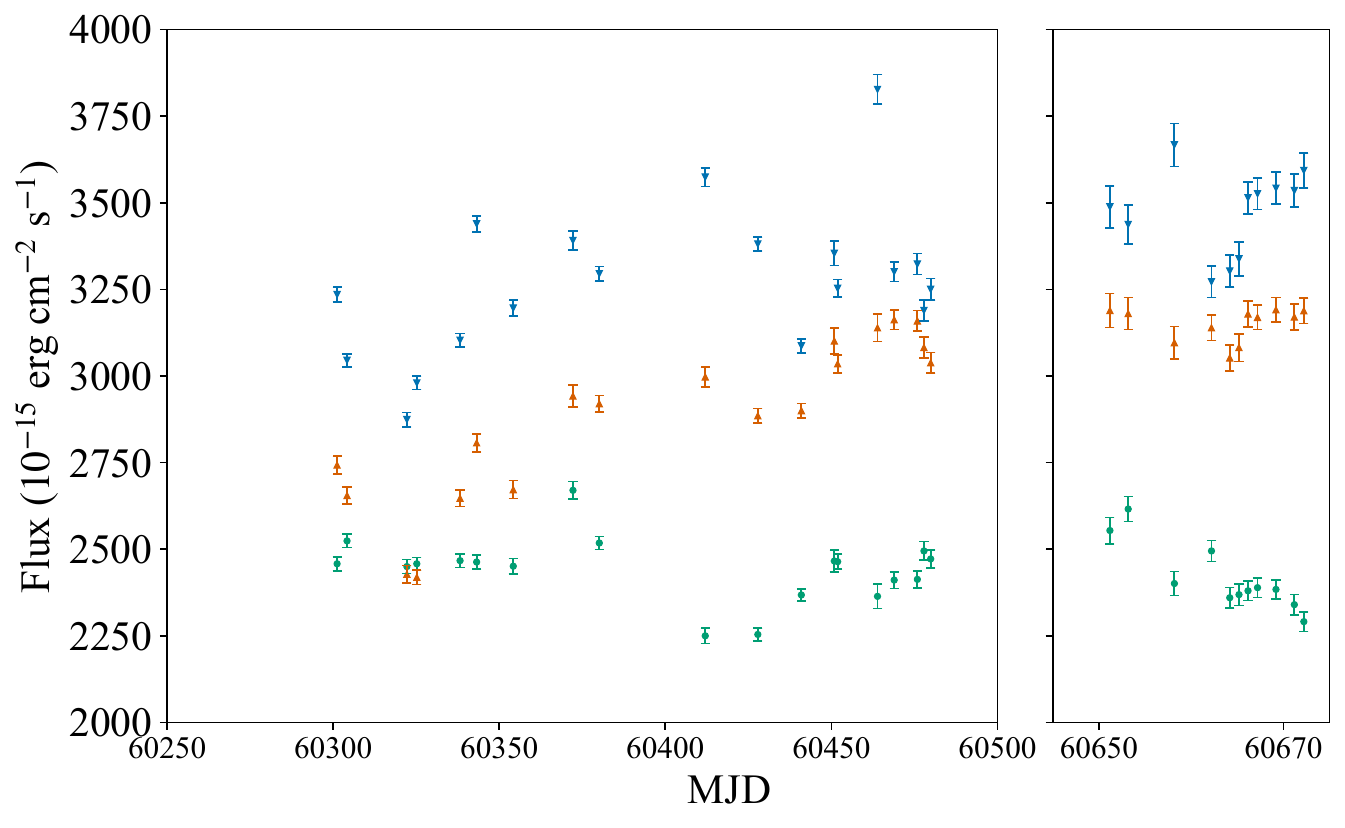}
    \caption{
    Temporal variations of the fluxes of the three Gaussian components
of the broad H$\beta$ emission line.
The symbols are the same as in Figure~\ref{fig:par-broad-Hb-fwhm}.
    Only the data obtained with KOOLS-IFU are shown.
}
  \label{fig:par-broad-Hb-norm}
\end{figure}

Figure~\ref{fig:par-broad-Hb-norm} shows the flux of each Gaussian component.
We find that the blue and red components exhibit flux variations that appear broadly similar to that of the total broad H$\beta$ flux. 
In contrast, the flux of the central component shows a different behavior, which is apparently inconsistent with the temporal variation of the central symmetric peak seen in Figure~\ref{fig:Hb_KOOLS}. 
This discrepancy may arise from the fitting procedure, in which the increase in the FWHM of the blue component affects the relative flux contribution of the central symmetric peak between the blue and central Gaussian components.

\begin{deluxetable*}{lcccccccccc}
\tablecaption{Broad-H$\beta$ fit parameter \label{tab:fit-params}}
\tablehead{
\colhead{} & \multicolumn{3}{c}{Blue} & \multicolumn{3}{c}{Center} & \multicolumn{3}{c}{Red} & \colhead{} \\
\cline{2-4}
\cline{5-7}
\cline{8-10}
\colhead{MJD} & \colhead{center}& \colhead{FWHM} & \colhead{flux} & \colhead{center}& \colhead{FWHM} & \colhead{flux} & \colhead{center}& \colhead{FWHM} & \colhead{flux} & \colhead{Instrument} \\
\colhead{} & \colhead{(nm)} & \colhead{(nm)}& \colhead{} & \colhead{(nm)} & \colhead{(nm)}& \colhead{} & \colhead{(nm)} & \colhead{(nm)}& \colhead{} &
} 
\startdata 
60288.10 & 
484.1 & $3.49 \pm 0.06$ & $1821 \pm 31$ &
487.6 & $3.28 \pm 0.04$ & $2716 \pm 38$ &
490.3 & $5.30 \pm 0.14$ & $1903 \pm 46$ & M\tablenotemark{a} \\
60301.19 & 
484.1 & $4.65 \pm 0.03$ & $3235 \pm 21$ &
487.6 & $2.88 \pm 0.02$ & $2458 \pm 20$ &
490.3 & $5.17 \pm 0.05$ & $2743 \pm 26$ &
K\tablenotemark{b} \\
$\dots$ & 
$\dots$ & $\dots$ & $\dots$ & 
$\dots$ & $\dots$ & $\dots$ & 
$\dots$ & $\dots$ & $\dots$ & $\dots$ \\
\enddata
\tablecomments{The Gaussian model flux is in units of $10^{-15}~\rm{erg~cm^{-2}~s^{-1}}$.}
\tablenotetext{a}{Observed with MALLS.}
\tablenotetext{b}{Observed with KOOLS-IFU.}
\end{deluxetable*}

\subsubsection{Mean-subtracted trailed spectrogram}
\label{ssec:trailed_Hb}
While the three-Gaussian fitting introduced in the previous subsection captures the overall features of the broad H$\beta$ profile and its temporal variations in a quantitative manner, it is not sufficient to trace the structures present in the data (see the lower panel of Figure \ref{fig:fit-3gauss}). 
Moreover, the three-Gaussian model is not physically motivated. 
In this section, we present the mean-subtracted trailed spectrogram of the broad H$\beta$ line to visualize the temporal variations of the line-profile structures without relying on parametric modeling.

\begin{figure}[htbp]
  \centering
  \includegraphics[width=1.0\linewidth]{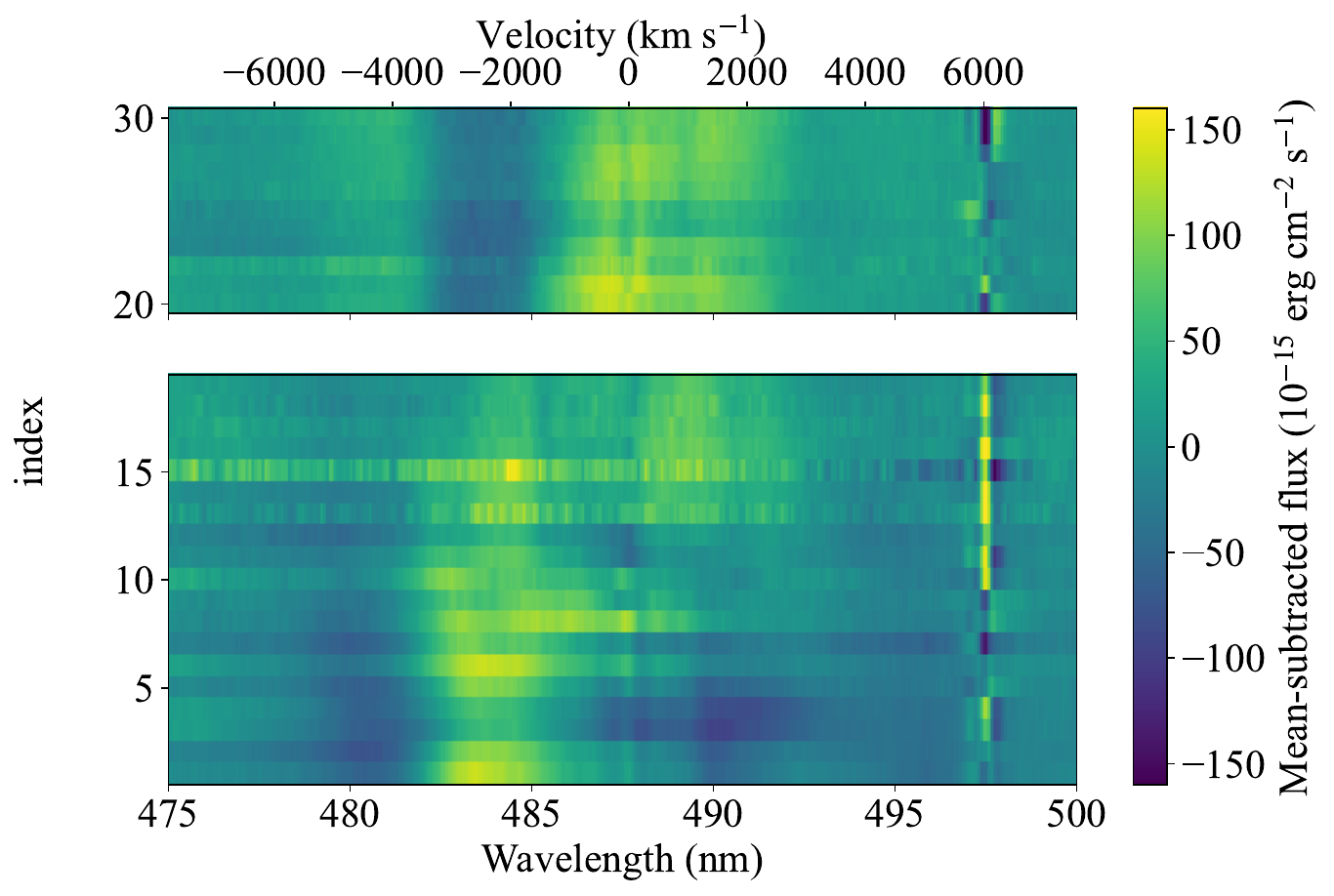}
  \caption{
  Mean-subtracted trailed spectrogram
of the broad H$\beta$ emission line obtained with KOOLS-IFU.
The spectra are ordered vertically in chronological order.
The lower panel shows the spectra between MJD$=60301$ and $60480$,
and the upper panel shows those between MJD$=60651$ and $60672$.
The color scale represents the residual flux,
as shown in the color bar on the right.
  }
  \label{fig:Hb_broad_profile_heatmap}
\end{figure}

Figure \ref{fig:Hb_broad_profile_heatmap} shows the mean-subtracted trailed spectrogram, 
with wavelength increasing to the right
and observing date increasing upward.
In this figure,
both horizontal stripe patterns and larger patches of bright and faint regions can be seen.
The former indicate that flux variations on short timescales occur across the entire broad H$\beta$ profile, whereas the latter show that the profile-shape changes seen in Figure \ref{fig:Hb_KOOLS} evolve on longer timescales of months to a year.

Regarding the profile variations on longer timescales, the remarkable change in the shape of the blue-shifted shoulder seen in Figure \ref{fig:Hb_KOOLS} is clearly visible in Figure \ref{fig:Hb_broad_profile_heatmap}. 
During the epochs with observation IDs $\lesssim$ 10, the residual flux at wavelengths shorter than $\sim$ 482 nm is fainter than the mean profile, while that at longer wavelengths is brighter.
This trend reverses after observation IDs $\gtrsim$ 20: the residual flux at wavelengths shorter than $\sim$ 482 nm becomes brighter than the mean profile, whereas the residual flux at longer wavelengths becomes fainter. 
On the other hand, the central peak and the red-shifted shoulder show a gradual increase in flux, and the flux increase at $\sim$ 490 nm occurs slightly earlier than that near the central peak.

\citet{horne2021} found a helical “Barber-Pole” pattern, with stripes drifting across the wavelength axis, in the trailed spectrograms of the \ion{C}{4} and Ly$\alpha$ line profiles of NGC 5548, which suggests an azimuthally rotating structure in the emission-line regions. 
However, no clear “Barber-Pole” pattern is seen in our trailed spectrogram of the broad H$\beta$ line of NGC 4151. 
This absence of systematic wavelength shifts during the monitoring period supports our fitting approach described in the previous subsection, in which the central wavelengths of the three Gaussian components were held fixed. 
The implications of the absence of a “Barber-Pole” pattern, as
well as the comparison between the timescale of the lineprofile variations and the relevant dynamical timescales, will be discussed in Section 5.

\subsubsection{Velocity-space binned light curves}
In the preceding subsections, we have shown that 
the complex broad H$\beta$ line profile broadly consists of
a central symmetric peak accompanied by blue- and 
red-shifted shoulders,
with variations on timescales of months to a year.
In contrast, the total broad H$\beta$ line flux varies 
on even shorter timescales, from days to a year.
While the mean-subtracted trailed spectrogram provides 
a qualitative view of the complex behavior of 
the broad H$\beta$ line profile variations,
examining the temporal variability across 
different parts of the line profile is beneficial for 
understanding the flux variations on different timescales.
For this purpose, in this subsection we present light curves
in different velocity bins of the broad H$\beta$ line 
and compare them with the continuum flux variations
from the central accretion disk.

\begin{figure*}[htbp]
  \centering
  \includegraphics[width=0.8\linewidth]{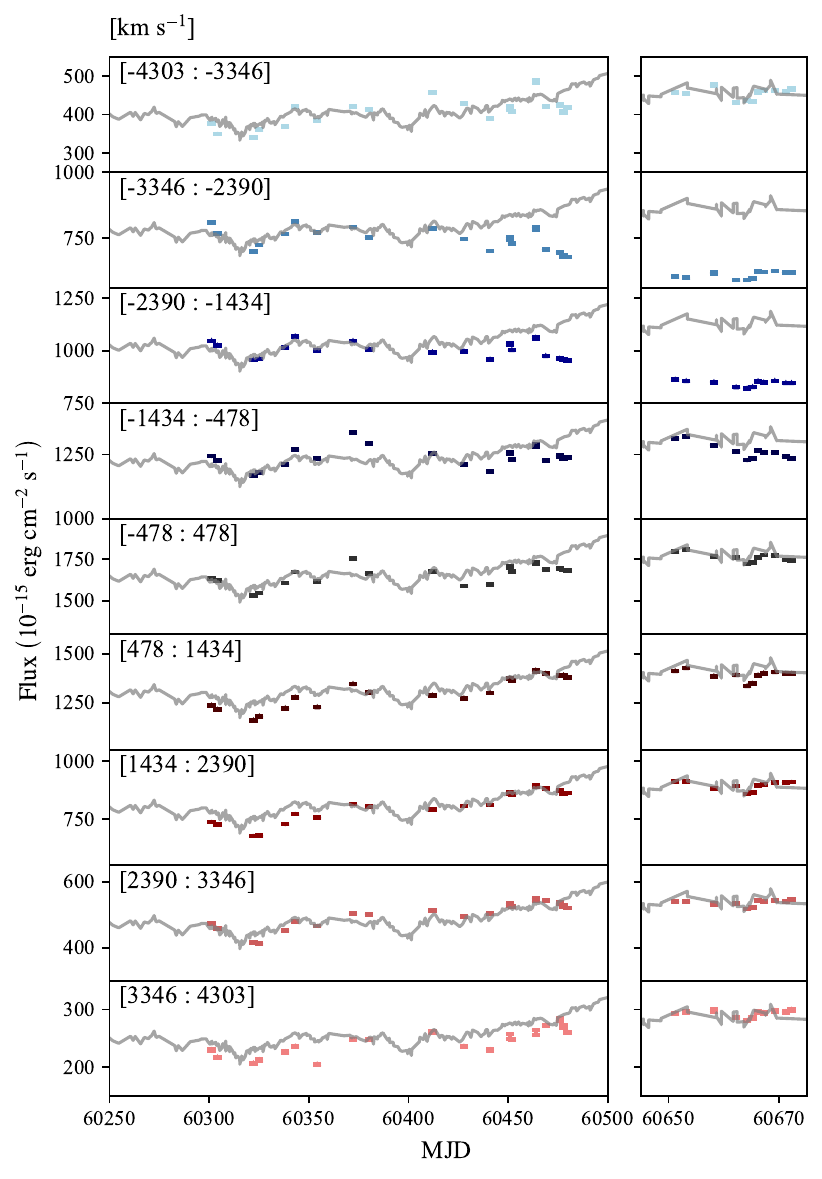}
  \caption{
  Velocity-binned light curves of the broad H$\beta$ emission line in NGC~4151.
  The nine panels are arranged from top to bottom in order of increasing redshift,
  and the numbers in the upper-left corner of each panel indicate the corresponding velocity bin.
  The data points show the broad H$\beta$ line flux in each velocity bin obtained with KOOLS-IFU.
  The gray lines represent the optical continuum light curve
  from \citet{feng2024} in the left panels
  and the ASAS-SN broad-band photometry in the right panels.
  The continuum light curves are vertically shifted for visual comparison with the H$\beta$ data, and a $-50$ mJy offset was applied to the ASAS-SN data to be consistent with the \citet{feng2024} light curve.}
  \label{fig:Hb_velocity_resolved_LC}
\end{figure*}

Figure~\ref{fig:Hb_velocity_resolved_LC} shows 
the light curves in different velocity bins
of the broad H$\beta$ line.
The velocity bins are defined by dividing the wavelength range
within $\pm7$~nm of the line center, corresponding to
$\pm4303~\mathrm{km~s^{-1}}$, into nine intervals.
The light curves are constructed by integrating 
the line flux within each velocity bin at each observing epoch.
The central wavelengths of the blue- and red-shifted components
in the three-Gaussian fit correspond to velocities of
$-2336$ and $1906~\mathrm{km~s^{-1}}$, respectively.
In addition, the pivot wavelength of the profile variation 
of the blue shoulder, $\sim482$~nm, corresponds to a velocity 
of $-3500~\mathrm{km~s^{-1}}$. 
Figure~\ref{fig:Hb_velocity_resolved_LC} also shows the light curve of the optical continuum emission for comparison.

Short-timescale features are identified in the light curves
of all velocity bins. For example, a prominent dip around 
MJD~$\sim60322$, as well as dips around MJD~$\sim60354$ and
$\sim60664$, are seen in the light curves.
These features are commonly observed 
across all velocity bins and are nearly synchronized with 
one another.
Since they are also nearly synchronized with the optical 
continuum light curve, these short-timescale flux-variation 
features can be interpreted as the reverberation response to 
variations in the ionizing radiation from the central engine 
that irradiates the BLR gas clouds.
Indeed, \citet{feng2024} performed a reverberation mapping analysis
between the optical continuum emission and the H$\beta$ line
during nearly the same observing period
and found a lag of approximately 3 days.
With such a short time lag, the flux-variation features 
in the continuum emission and the broad H$\beta$ line 
appear nearly simultaneous
in Figure~\ref{fig:Hb_velocity_resolved_LC}.

As indicated by the trailed spectrogram,
the long-timescale flux variations are found to differ among the velocity bins.
During MJD~$\sim60420$--$60480$ (observation IDs $\sim10$--19),
the emission-line fluxes in the velocity bins at
$>-478~\mathrm{km~s^{-1}}$ showed an increasing trend,
whereas those at $<-478~\mathrm{km~s^{-1}}$
remained relatively stable or showed a decreasing trend.
From MJD~$\sim60420$--$60480$
to $\sim60650$--$60670$ (observation IDs $\gtrsim20$),
the fluxes in the velocity bins of
$-3346$ to $-2390~\mathrm{km~s^{-1}}$ and
$-2390$ to $-1434~\mathrm{km~s^{-1}}$
exhibited a significant decrease,
thereby explaining the pronounced fading of the blue shoulder
at wavelengths $\gtrsim 482$~nm.
During the same period, the optical continuum flux
showed an increasing trend from MJD~$\sim60420$--$60480$
and reached a plateau at MJD~$\sim60650$--$60670$.
The long-timescale flux-variation trend observed in the velocity bins
at $>-478~\mathrm{km~s^{-1}}$ may be interpreted
as a reverberation response to the continuum variability.
In contrast, the flux variations in the velocity bins at
$<-478~\mathrm{km~s^{-1}}$ are unlikely to be explained
by a simple reverberation response alone,
indicating that other flux-variation mechanisms are required.

\subsubsection{RMS spectra on different timescales}
\label{sec:result_rms}
From our analysis of the broad H$\beta$ line-profile variations,
different types of flux variation with different temporal properties
are suggested.
One appears to be consistent with a reverberation response to
flux variations from the accretion disk,
while the other is observed as line-profile variations
on timescales of months to a year,
whose physical origin remains unclear.
To investigate them separately,
we divide the full data set into three distinct observing intervals
(hereafter S1, S2, and S3),
and examine the root-mean-square (rms) spectrum \citep{peterson2004}
for each observing interval, referred to as the seasonal rms spectrum,
as well as the rms spectrum among the seasonal mean spectra
of the three observing intervals, the long-term rms spectrum.

Table~\ref{tab:obs_log} presents the data set for
each observing interval,
and Figure~\ref{fig:comp_feng} shows the corresponding intervals
as colored background bands in the light curves.
The S1 and S2 intervals split the first six months
of our monitoring campaign roughly in half,
while S3 corresponds to an intensive monitoring period
of approximately 20 days.
For the calculation of the long-term rms spectrum,
each seasonal mean spectrum is normalized by the host-galaxy-subtracted AGN continuum flux estimated from a nearby off-line continuum window,
in order to mitigate the contribution of the reverberation response to the profile.

\begin{deluxetable}{lccc}
\tablecaption{Data Sets for the Three Observing Intervals
\label{tab:obs_log}}
\tablewidth{0pt}
\tablehead{
\colhead{Season} &
\colhead{MJD} &
\colhead{Date (YYYY/MM/DD)} &
\colhead{$N_{\rm obs}$}
}
\startdata
S1 & 60301 -- 60380 & 2023/12/22 -- 2024/03/10 & 9  \\
S2 & 60412 -- 60480 & 2024/04/11 -- 2024/06/18 & 10 \\
S3 & 60651 -- 60672 & 2024/12/06 -- 2024/12/27 & 11 \\
\enddata
\end{deluxetable}

\begin{figure*}[htbp]
  \centering
  \includegraphics[width=0.68\linewidth]{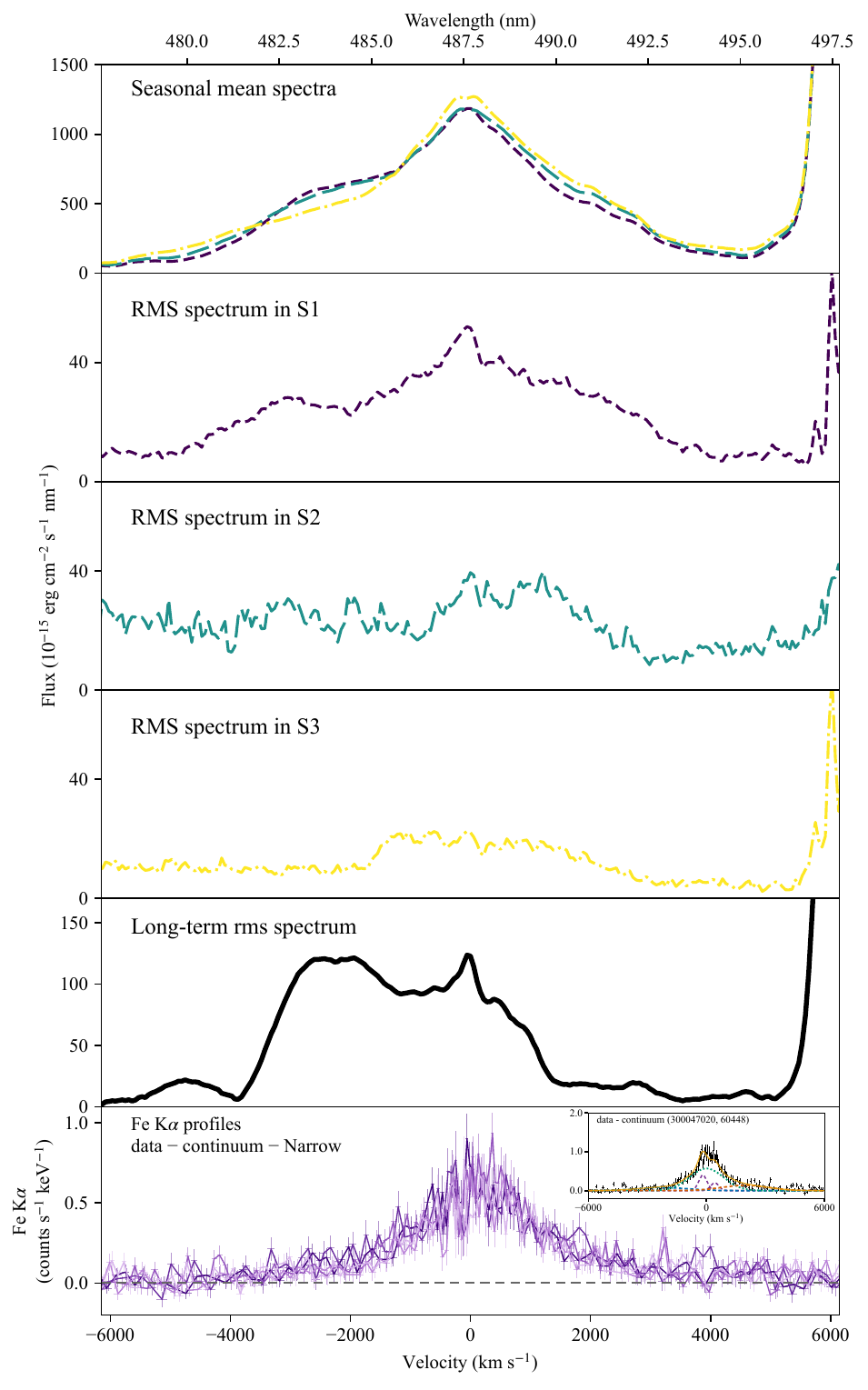}
  \caption{
  The seasonal mean and rms spectra, and the long-term rms spectrum of the broad H$\beta$ line, together with the Fe K$\alpha$ line profiles.
Top panel: The seasonal mean spectrum of the broad H$\beta$ component for each season (S1, S2, and S3).
S1, S2, and S3 are represented by the purple dashed, cyan long-dashed, and yellow dot-dashed lines, respectively, with the colors corresponding to the periods shown in the color band of Figure~\ref{fig:comp_feng}.
Middle four panels: The seasonal rms spectra for S1, S2, and S3, respectively,
and the long-term rms spectrum, calculated from the three seasonal mean spectra shown in the top panel.
Bottom panel: The Fe K$\alpha$ line profiles obtained in the five XRISM PV observations, after subtraction of the continuum and narrow Fe K$\alpha$ component, are plotted on the same velocity scale as the H$\beta$ profiles. The five observations are shown in chronological order from dark to light purple. 
The inset shows an example of the Fe K$\alpha$ profile fitting performed by Zhao et al. (submitted), with the observation ID and MJD given in parentheses. The blue dashed, green dotted, and red dashed lines represent the blue, central, and red broad components, respectively. The purple dashed lines represent the narrow Fe K$\alpha_1$ and Fe K$\alpha_2$ components, which are subtracted from the observed spectra shown in the bottom panel.
}
  \label{fig:Hb_mean_rms_time_resolve}
\end{figure*}

Figure~\ref{fig:Hb_mean_rms_time_resolve}
shows the seasonal mean and rms spectra.
The high spectral resolution and signal-to-noise ratios of our data
allow us to reveal that the profiles of the seasonal rms spectra
are highly asymmetric and differ significantly among the three observing intervals.
Such asymmetry was not evident in the rms spectrum presented by
\citet{feng2024}, which was constructed from their data
obtained over an observing period approximately corresponding
to S1$+$S2.

The S1 rms spectrum shows a profile consisting of
a central bump with blue- and red-shifted shoulders,
which broadly resembles that of the S1 mean spectrum.
However, we find some differences between them.
For example, the wavelength of the blue-shifted shoulder
in the rms spectrum is slightly shorter than
that in the mean spectrum,
and the flux ratios of the red-shifted shoulder
relative to the central bump and the blue-shifted shoulder
appear to be larger in the rms spectrum than in the mean spectrum.
From the velocity-space binned emission-line light curves,
the short-term flux variations are significant
during the S1 observing interval,
and they appear to follow the continuum flux variations.
During S1, the rms spectrum is likely to 
largely reflect the line profile of flux variations
associated with the reverberation response.

The profile of the S2 rms spectrum is different from that of S1.
We find a bump extending from around the line center
to longer wavelengths,
which appears to be associated with the central bump and 
the red-shifted shoulder,
while the blue-shifted shoulder is very weak.
As pointed out in the previous section,
the emission-line flux corresponding to the blue-shifted shoulder
remained relatively stable during S2, leading to a weak rms signal.
Although the rms spectrum is constructed from the data spanning
approximately 70 days to probe short-timescale variability,
the S2 rms spectrum may reflect contributions 
from reverberation response
as well as long-term line-profile variation.

The S3 rms spectrum is weak compared to those of S1 and S2,
reflecting relatively small flux variations during S3.
Nevertheless, a dip around MJD~$\sim60664$ is seen 
in both the continuum and emission-line light curves 
across all velocity bins,
suggesting the presence of a reverberation response.
The line profile of the S3 rms spectrum is different
from that of the S1 rms spectrum.
In particular, the blue-shifted shoulder in S3 is almost absent
in the rms spectrum,
in contrast to the prominent blue-shifted shoulder seen in S1.
Assuming that the flux variation scales with the mean flux,
the decrease of the blue-shifted shoulder flux from S1 to S3
seen in the mean spectra partly explains
the weakened blue-shifted feature in the rms profile,
but cannot fully account for it,
given that the blue-shifted shoulder remains significant
in the S3 mean spectrum.
We note that a decreasing trend in the emission-line flux
during S3 in the [$-1434$--$-478$]~$\mathrm{km\,s^{-1}}$ bin
also contributes to the rise of the rms signal
at the corresponding wavelengths.

Figure~\ref{fig:Hb_mean_rms_time_resolve}
also shows the long-term rms spectrum.
The line profile of the long-term rms spectrum
is markedly different from those of the seasonal mean
and rms spectra.
The most prominent feature is a large bump
at wavelengths corresponding to the blue-shifted shoulder
seen in the seasonal mean and rms spectra,
reflecting the significant long-term flux and profile variations
of the blue-shifted shoulder.
A central bump is another notable feature.
In contrast, the red-shifted shoulder is almost absent
in the long-term rms spectrum.
This long-term rms spectrum serves to examine
the line-profile of flux variations associated with
variability components other than the reverberation response,
which are discussed in the following section.

\subsection{A Disk Model for the Long-Term H$\beta$ Profile Evolution}
\label{sec:result_diskmodel}

The broad H$\beta$ emission line was observed to show
an asymmetric and complex profile characterized by
a central symmetric peak with blue- and red-shifted shoulders.
Both the line flux and the line profile were observed to vary
with time,
including a flux-variation component nearly synchronized with
the optical continuum and a significant long-term decrease of the
blue-shifted shoulder over about a year.
To characterize the long-term evolution of the asymmetric broad H$\beta$ profile, we modeled the seasonal mean spectra as the sum of a double-peaked profile produced by a non-axisymmetric disk-like BLR and a central Gaussian profile. The disk component includes non-axisymmetric emissivity patterns represented by two hot spots.

\subsubsection{Model description}
The model profile is expressed as
\begin{equation}
F(v) = F_{\rm disk}(v) + F_{\rm cen}(v),
\end{equation}
where $F_{\rm disk}(v)$ and $F_{\rm cen}(v)$ represent the disk and central Gaussian components, respectively, in the radial velocity bin centered at $v$.

The disk component was modeled as emission from a relativistic Keplerian disk following \citet{chen1989_a}, with a non-axisymmetric emissivity structure based on \citet{storchi-Bergmann2003}.
The line-emitting disk extends from an inner radius $r_{\rm in}$ to
an outer radius $r_{\rm out}$, with an underlying axisymmetric
emissivity proportional to $r^{-q}$.
In our preliminary fitting with a spiral-arm emissivity-perturbation model following \citet{storchi-Bergmann2003}, we found that it was difficult to simultaneously reproduce the blue- and red-shifted shoulder features well and that there were multiple peaks in the posterior distributions of some model parameters obtained from Markov chain Monte Carlo (MCMC) fitting. We then adopted two Gaussian hot spots as a simple phenomenological prescription for the non-axisymmetric emissivity perturbation on the disk, allowing us to characterize the blue- and red-shifted shoulder features separately.
The emissivity distribution is written as
\begin{equation}
\epsilon(r,\phi)
=
\epsilon_0 r^{-q}
\left[
1 + G_{\rm b}(r,\phi) + G_{\rm r}(r,\phi)
\right],
\end{equation}
where
\begin{equation}
G_{\rm b}(r,\phi)
\propto
\exp\left[
-\frac{
\left(r\cos\phi-r_{\rm b}\cos\phi_{\rm b}\right)^2
+
\left(r\sin\phi-r_{\rm b}\sin\phi_{\rm b}\right)^2
}
{2\sigma_{r,{\rm b}}^2}
\right],
\end{equation}
and
\begin{equation}
G_{\rm r}(r,\phi)
\propto
\exp\left[
-\frac{
\left(r\cos\phi-r_{\rm r}\cos\phi_{\rm r}\right)^2
+
\left(r\sin\phi-r_{\rm r}\sin\phi_{\rm r}\right)^2
}
{2\sigma_{r,{\rm r}}^2}
\right].
\end{equation}
Here, $(r_{\rm b},\phi_{\rm b})$ and
$(r_{\rm r},\phi_{\rm r})$ define the center positions of the blue and
red hot spots on the disk, respectively, and
$\sigma_{r,{\rm b}}$ and $\sigma_{r,{\rm r}}$ characterize their
spatial widths.
The axisymmetric disk, blue hot spot, and red hot spot components are normalized independently, and the resulting disk line profile is expressed as
\[
F_{\rm disk}(v)
=
N_{\rm d}D(v)
+
N_{\rm b}H_{\rm b}(v)
+
N_{\rm r}H_{\rm r}(v),
\]
where \(D(v)\), \(H_{\rm b}(v)\), and \(H_{\rm r}(v)\) are the normalized line profiles of the axisymmetric disk, blue hot spot, and red hot spot, respectively, and \(N_{\rm d}\), \(N_{\rm b}\), and \(N_{\rm r}\) are their integrated flux normalizations.
We fixed the disk inclination at $i=45^\circ$,
consistent with previous estimates of $i\approx40^\circ$--$60^\circ$
for the BLR, dust torus, and NLR
\citep[e.g.,][]{das2005,Bentz_2022,2022ApJ...940...28K},
and adopted an emissivity index of $q=2$
based on preliminary fits with $q=$1, 2, and 3.
Following \citet{storchi-Bergmann2017}, we also adopted
a local Gaussian broadening of
$\sigma_{\rm loc}=500~{\rm km~s^{-1}}$.

The central Gaussian component is described by
\begin{equation}
F_{\rm cen}(v)
=
\frac{N_{\rm c}}{\sqrt{2\pi}\sigma_{\rm c}}
\exp\left[
-\frac{(v-v_{\rm c})^2}{2\sigma_{\rm c}^2}
\right],
\end{equation}
where $N_{\rm c}$, $v_{\rm c}$, and $\sigma_{\rm c}$ are the integrated flux normalization, central velocity, and velocity dispersion, respectively.

The velocity offset of the disk component, $v_{\rm d}$,
was fixed to that of the central Gaussian component,
$v_{\rm c}$.
The value of $v_{\rm c}$ was determined from the peak of
the smoothed seasonal mean spectrum over the velocity
range of $-1500$ to $1500~{\rm km~s^{-1}}$,
and we adopted $v_{\rm c}=v_{\rm d}=-50~{\rm km~s^{-1}}$
for all three seasons.

\subsubsection{Fitting procedure}
We fitted the seasonal mean spectra of S1, S2, and S3 over the
velocity range of $-5000$ to $+4000~{\rm km~s^{-1}}$.
The upper limit was chosen to avoid contamination from
the [O III] emission lines.
The uncertainties of the seasonal mean spectra were estimated
from the seasonal rms spectra divided by the square root of
the number of spectra in each season, with the flux uncertainty
estimated in Section 3 added in quadrature after scaling
by the same factor.

We independently fitted the spectra of S1, S2, and S3
in two stages, with 13 free parameters for each season.
In the first stage, a series of preliminary fits were carried out
to obtain initial parameter values and walker positions
for the MCMC analysis in the second stage.
First, we fitted the spectra with the axisymmetric disk plus
central Gaussian components using a weighted least-squares method.
Next, initial parameters for the two hot spots were estimated
from the residual profiles on the blue and red sides.

In the second stage, all 13 free parameters were re-estimated
using MCMC with the \texttt{emcee} package
\citep{2013PASP..125..306F}.
We imposed priors and constraints on the model parameters,
as summarized in Table~\ref{table:disk_fit_params}.
The azimuthal angles of the blue and red hot spots were
restricted to $90^\circ<\phi_{\rm b}<180^\circ$ and
$270^\circ<\phi_{\rm r}<360^\circ$, respectively,
to avoid mirror-image degeneracy.
Here, $\phi=90^\circ$ and $270^\circ$ correspond to
the maximally approaching and receding sides of the disk,
respectively.
During preliminary fitting, we inspected the corner plots and adjusted the priors and constraints on some of the model parameters.
We imposed relatively broad priors on the radii of the
blue and red hot spots to reduce the degeneracy between
their radii and azimuthal angles.
We required the axisymmetric disk component to contribute
at least 40\% of the total line flux and to be the largest
of the four components, and imposed a broad prior on the
combined flux fraction of the two hot spots to limit
their contributions.
Furthermore, we imposed soft penalties when the peaks
of the blue and red hot spots were less than
$150~{\rm km~s^{-1}}$ farther from the line center
than the corresponding peaks of the axisymmetric disk component.

\begin{figure*}
\centering
\includegraphics[width=0.52\textwidth]{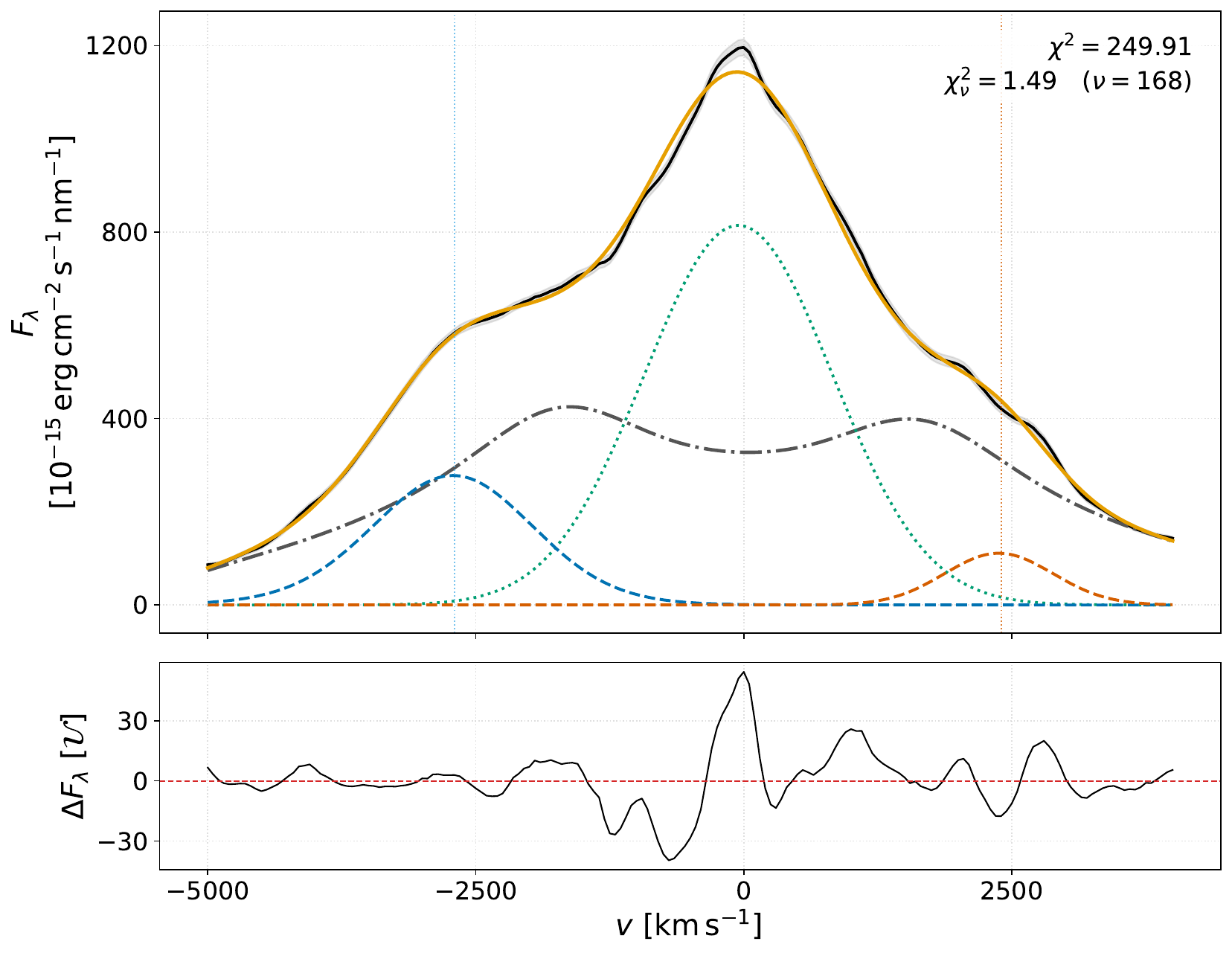}
\includegraphics[width=0.52\textwidth]{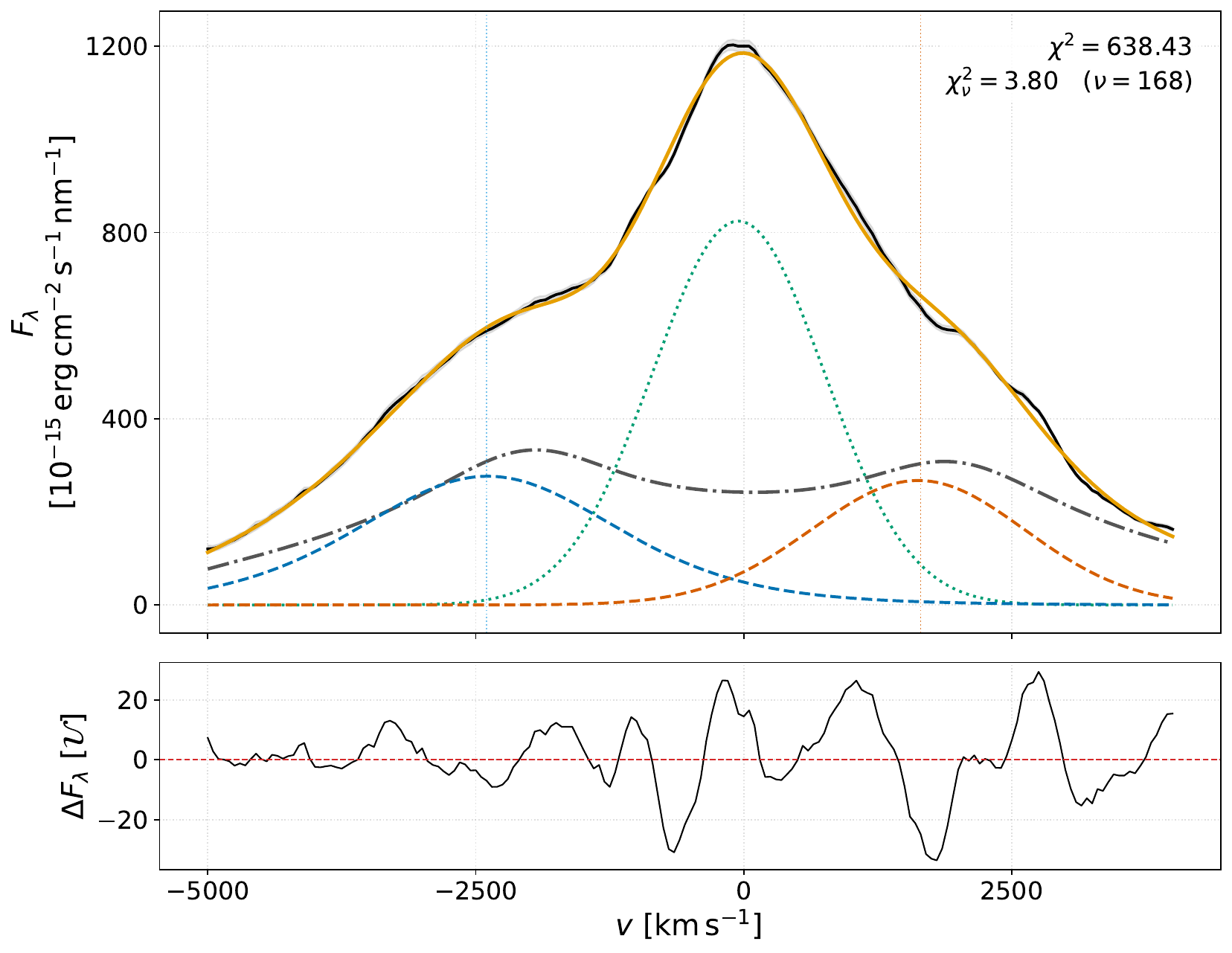}
\includegraphics[width=0.52\textwidth]{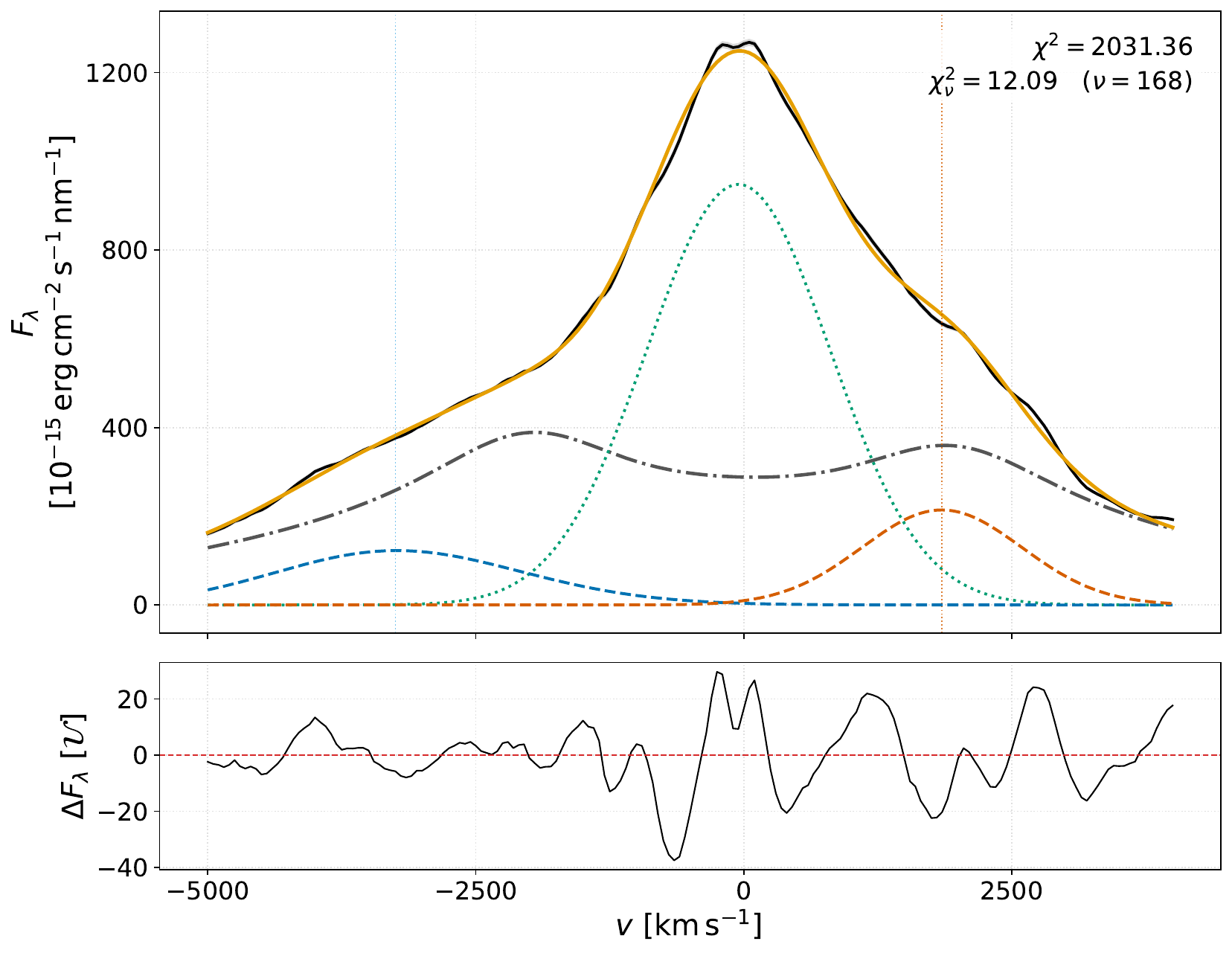}
\caption{
Best-fit model profiles for the broad H$\beta$ line
in S1, S2, and S3.
In the upper panels,
the black solid lines represent the observed broad H$\beta$
profiles, and the gray shaded regions indicate the
$\pm1\sigma$ uncertainties of the data.
The orange solid lines represent the total
best-fit model profiles.
The dark-gray dot-dashed lines represent
the axisymmetric disk component, while the blue
and red dashed lines represent
the blue and red hot-spot components, respectively.
The blue and red vertical lines indicate the peak velocities of the corresponding hot-spot components.
The green dotted lines represent the
central Gaussian component.
The lower panels show the residuals between the
observed and best-fit model profiles.
}
\label{fig:disk_fit_profile}
\end{figure*}

\begin{deluxetable*}{llcccl}
\tablecaption{Parameters of the Disk + Central Gaussian Model
\label{table:disk_fit_params}}
\tablewidth{0pt}
\tablehead{
  \colhead{Parameter [unit]} &
  \colhead{Description} &
  \colhead{S1} &
  \colhead{S2} &
  \colhead{S3} &
  \colhead{Prior / constraints}
}
\startdata
\sidehead{Axisymmetric disk}
$N_d$ [$10^6\,U\,\mathrm{km\,s^{-1}}$]
& Integrated normalization
& $2.824^{+0.073}_{-0.070}$
& $2.370^{+0.026}_{-0.021}$
& $3.106^{+0.041}_{-0.036}$
& \\
$r_{\rm in}$ [$R_g$]
& Inner radius
& $1201^{+41}_{-36}$
& $1160^{+53}_{-64}$
& $706^{+55}_{-59}$
& $\ln r_{\rm in}\sim\mathcal{U}(\ln 30,\ln 4000)$ \\
$r_{\rm out}$ [$R_g$]
& Outer radius
& $19464^{+1289}_{-1186}$
& $13694^{+604}_{-507}$
& $13261^{+319}_{-261}$
& $\ln r_{\rm out}\sim\mathcal{N}(\ln 16710.17,[\ln(1.10)]^2)$ \\
\sidehead{Blue hot spot}
$N_b$ [$10^6\,U\,\mathrm{km\,s^{-1}}$]
& Integrated normalization
& $0.533^{+0.009}_{-0.008}$
& $0.869^{+0.023}_{-0.022}$
& $0.351^{+0.008}_{-0.007}$
& \\
$r_b$ [$R_g$]
& Center radius
& $3244^{+852}_{-893}$
& $3191^{+543}_{-543}$
& $740^{+65}_{-63}$
& $\log_{10}r_b\sim\mathcal{N}(\log_{10}5600,0.45^2)$ \\
$\sigma_{r,b}$ [$R_g$]
& Spatial width
& $609^{+294}_{-250}$
& $1007^{+274}_{-245}$
& $124^{+19}_{-18}$
& $0<\sigma_{r,b}/r_b<0.8$ \\
$\phi_b$ [deg]
& Azimuth
& $132.5^{+7.5}_{-7.2}$
& $141.2^{+3.5}_{-3.3}$
& $150.3^{+1.3}_{-1.3}$
& $90^{\circ}$--$180^{\circ}$ \\
\sidehead{Red hot spot}
$N_r$ [$10^6\,U\,\mathrm{km\,s^{-1}}$]
& Integrated normalization
& $0.145^{+0.007}_{-0.006}$
& $0.663^{+0.021}_{-0.020}$
& $0.396^{+0.008}_{-0.008}$
& \\
$r_r$ [$R_g$]
& Center radius
& $7082^{+887}_{-2366}$
& $1192^{+60}_{-67}$
& $728^{+57}_{-60}$
& $\log_{10}r_r\sim\mathcal{N}(\log_{10}8500,0.45^2)$ \\
$\sigma_{r,r}$ [$R_g$]
& Spatial width
& $287^{+340}_{-207}$
& $186^{+15}_{-17}$
& $53^{+6}_{-6}$
& $0<\sigma_{r,r}/r_r<0.8$ \\
$\phi_r$ [deg]
& Azimuth
& $291.1^{+20.2}_{-14.9}$
& $346.8^{+0.6}_{-0.5}$
& $350.3^{+0.8}_{-0.7}$
& $270^{\circ}$--$360^{\circ}$ \\
\sidehead{Disk: fixed parameters}
$i$ [deg]
& Disk inclination
& 45 & 45 & 45
& Fixed \\
$q$
& Emissivity index
& 2 & 2 & 2
& Fixed \\
$\sigma_{\rm loc}$ [$\mathrm{km\,s^{-1}}$]
& Local broadening
& 500 & 500 & 500
& Fixed \\
$v_d$ [$\mathrm{km\,s^{-1}}$]
& Velocity offset
& $-50$ & $-50$ & $-50$
& Fixed, tied to $v_c$ \\
\sidehead{Central Gaussian}
$N_c$ [$10^6\,U\,\mathrm{km\,s^{-1}}$]
& Integrated normalization
& $1.784^{+0.072}_{-0.075}$
& $1.650^{+0.034}_{-0.036}$
& $2.038^{+0.017}_{-0.018}$
& $\ln N_c\sim\mathcal{N}(\ln N_{c,\rm pre},1.2^2)$ \\
$\sigma_c$ [$\mathrm{km\,s^{-1}}$]
& Velocity dispersion
& $874^{+21}_{-22}$
& $799^{+8}_{-8}$
& $856^{+5}_{-5}$
& $\sigma_c\sim\mathcal{N}(900,350^2)$;
  $500<\sigma_c<1500$ \\
\sidehead{Central Gaussian: fixed parameters}
$v_c$ [$\mathrm{km\,s^{-1}}$]
& Velocity offset
& $-50$ & $-50$ & $-50$
& Fixed from the profile peak \\
\sidehead{Goodness of fit}
$\chi^2_\nu$
& Reduced chi-square
& 1.49 & 3.80 & 12.09
& --- \\
\enddata
\tablecomments{
The fitted values are posterior medians, with uncertainties
corresponding to the 16th and 84th percentiles.
Here, $R_g=GM_{\rm BH}/c^2$ and
$U=10^{-15}\,\mathrm{erg\,cm^{-2}\,s^{-1}\,nm^{-1}}$.
The quantity $N_{c,\rm pre}$ denotes the central Gaussian
normalization obtained from preliminary fitting for each season.
}
\end{deluxetable*}

\subsubsection{Fitting results}
Table~\ref{table:disk_fit_params} also summarizes the posterior
median parameter values, with uncertainties given by the
16th--84th percentile ranges.
Figure~\ref{fig:disk_fit_profile} shows the best-fit model
line profiles and the corresponding residuals for S1, S2,
and S3.
The model profiles were constructed using the maximum
a posteriori parameter estimates.
Although some systematic structures remain in the residuals,
we find that the best-fit model reproduces the main features
of the broad H$\beta$ profile well in all three seasons,
including the asymmetric blue- and red-shifted shoulders
and the changes in their profiles from S1 to S3.
The relatively large reduced chi-square value for S3
can be partly attributed to the smaller uncertainties
of its seasonal mean spectrum,
as the seasonal rms spectrum of S3 is considerably weaker
than those of S1 and S2
(Figure~\ref{fig:Hb_mean_rms_time_resolve}).
The resulting posterior distributions are presented in
Figures~\ref{fig:S1_disk_fit_corner}--\ref{fig:S3_disk_fit_corner}
in Appendix~A, showing parameter degeneracies.

\begin{figure*}
\centering
\includegraphics[width=0.65\textwidth]{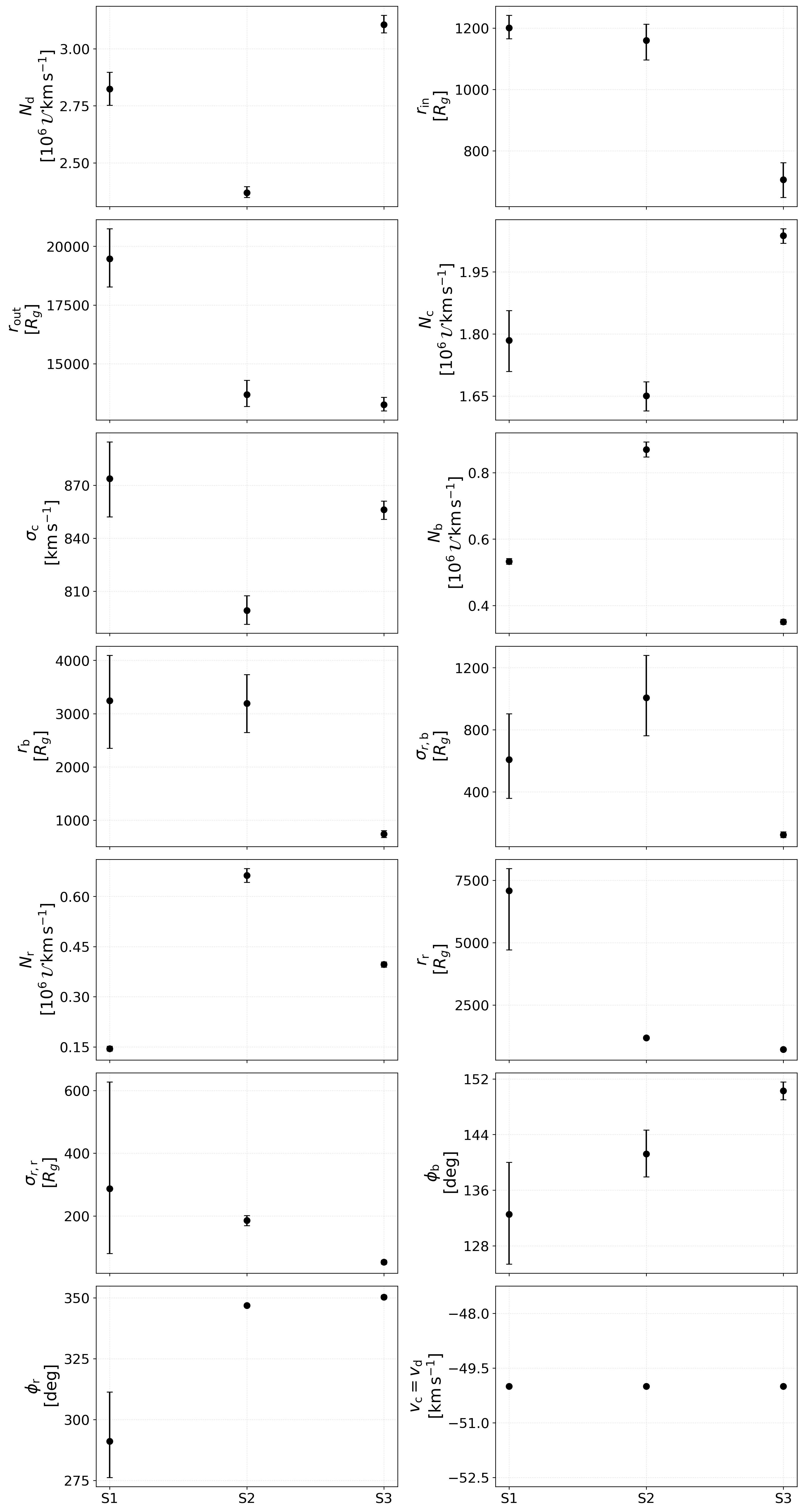}
\caption{
The temporal changes of the fitted disk-model parameters from S1 to S3.
The horizontal axis represents the observing seasons S1, S2, and S3.
The data points represent the posterior median values, with error bars indicating the 16th--84th percentile ranges.}
\label{fig:evolution_fit_parameter}
\end{figure*}

Figure~\ref{fig:profiles_fit_parameter} compares the best-fit
profiles of the individual model components among S1, S2,
and S3.
Figure~\ref{fig:evolution_fit_parameter} shows the
corresponding variations in the fitted parameters.

The axisymmetric disk component faded from S1 to S2
and then brightened in S3, with relatively modest
flux variations of approximately 20--30\%.
The separation between the two peaks of the disk
profile increased from S1 to S2 and S3.
This is consistent with the decrease in $r_{\rm out}$,
although the relatively strong prior imposed on this
parameter makes its interpretation difficult.
The high-velocity wings on both sides of the disk profile
became progressively shallower from S1 to S3,
consistent with the decrease in $r_{\rm in}$
by approximately a factor of two.
This may partly account for the increase in the flux
blueward of the shoulder in the observed broad
H$\beta$ profile from S1 to S3, although changes
in the blue hot-spot component may also contribute.

The profile of the blue hot-spot component became
broader from S1 to S2 and remained similarly broad in S3.
The peak velocity shifted slightly redward from S1 to S2,
and then blueward past the S1 position in S3,
accompanied by a decrease in the peak flux.
The integrated flux increased from S1 to S2
and then decreased in S3 by approximately
a factor of two.
The radius $r_{\rm b}$ remained nearly unchanged
from S1 to S2 but decreased by a factor of
approximately four in S3.
The spatial width $\sigma_{\rm r,b}$ increased
by a factor of approximately two from S1 to S2,
and then decreased by approximately an order of magnitude
in S3.
Meanwhile, the azimuthal angle $\phi_{\rm b}$
increased slightly but monotonically from S1 to S3.
These profile changes may also partly account for
the decrease of the blue-shoulder feature,
accompanied by an increase in the flux blueward
of the shoulder in the observed broad H$\beta$
profile from S1 to S3.
The changes in the peak velocity and width
result from the combined effects of $r_{\rm b}$,
$\sigma_{\rm r,b}$, and $\phi_{\rm b}$.
However, these parameters exhibit degeneracies,
as shown in
Figures~\ref{fig:S1_disk_fit_corner}--\ref{fig:S3_disk_fit_corner},
making it difficult to determine their individual
contributions to the model profile changes.

The peak flux, velocity width, and integrated flux
of the red hot-spot component
increased from S1 to S2 and then decreased in S3,
while the peak velocity shifted blueward and then redward.
However, the observed red-shoulder feature is not very
prominent and shows only modest long-term variability.
The fitted red hot-spot parameters,
particularly those for S1
when the red-shoulder feature was weakest,
and hence their temporal variations,
should therefore be interpreted with caution.

The central Gaussian component showed relatively
modest temporal variations in its profile shape
and flux.
The integrated flux decreased from S1 to S2
and then increased in S3, with variations of
approximately 20\%.
The velocity width also decreased from S1 to S2
and then increased in S3.
The flux variations and the velocity widths
are broadly consistent with those of the central
component obtained from the three-Gaussian fitting
in Section~4.2.1.

\begin{figure*}[!t]
\centering
\includegraphics[width=0.7\textwidth]{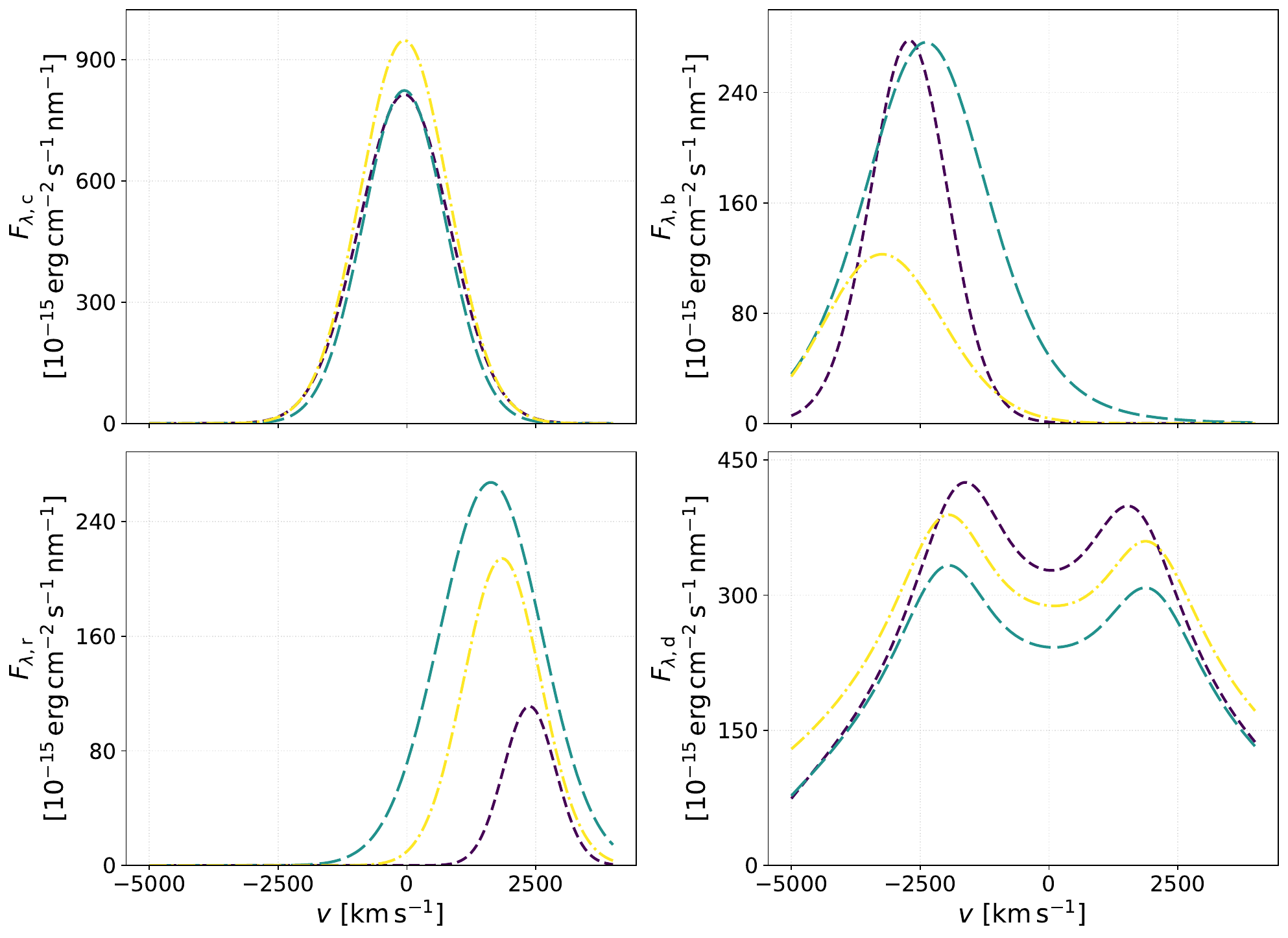}
\caption{
Best-fit line profiles of the individual model components
for S1, S2, and S3.
The upper left panel shows the central Gaussian components,
the upper right panel shows the blue hot-spot components,
the lower left panel shows the red hot-spot components,
and the lower right panel shows the axisymmetric disk components.
S1, S2, and S3 are represented by the purple dashed,
cyan long-dashed, and yellow dot-dashed lines, respectively,
following the color and line-style conventions of
Figure~\ref{fig:Hb_mean_rms_time_resolve}.
}
\label{fig:profiles_fit_parameter}
\end{figure*}

\section{Discussion} \label{sec:Discussion}
\subsection{Two-Component Picture of the BLR}
The observed complex H$\beta$ profile and its variability suggest that the BLR consists of multiple structural components
and that the observed flux variations arise from different mechanisms,
including reverberation responses and intrinsic variability.
We consider a two-component picture of the BLR
as a framework for interpreting these results.
Such two-component pictures have also been investigated
in previous studies
\citep[e.g.,][]{strateva2003,popovi2004,hu2020,nagoshi2024}.
Figure~\ref{fig:oxblr}(a) shows a schematic illustration of our two-component picture of the BLR.
In this picture,
the broad H$\beta$ line profile is interpreted as a composite of
a central, single-peaked component arising from a virialized gas region with approximately isotropic velocity dispersion
and a double-peaked component originating from a more compact,
disk-like structure.
This picture is motivated by previous studies showing that
double-peaked profiles of broad emission lines
have long been observed in low-luminosity AGNs, radio galaxies,
and Seyfert galaxies,
where they have often been interpreted using disk-like BLR models.

\subsubsection{Profile variation of the blue-shifted shoulder}
First, we examine
the long-term flux and profile variations
of the blue-shifted shoulder on timescales of months to a year
within a disk-like BLR picture.
Indeed, \citet{storchi-Bergmann2017} successfully reproduced
a double-peaked H$\alpha$ profile observed in NGC 4151
using a BLR model with a disk-like structure
and a non-uniform surface-brightness distribution.
Such non-uniform and non-axisymmetric disk emission is expected
to produce line-profile variations through disk rotation,
and many previous studies have interpreted
long-term profile variations of double-peaked broad emission lines
in terms of rotating disk models
\citep[e.g.,][]{storchi-Bergmann2003,schimoia2012,schimoia2017,ward2024}.

We estimated the rotational timescale of the disk region
responsible for the blue-shifted shoulder
from the orbital period assuming Keplerian rotation as
\begin{equation}
\tau_{\mathrm{rot}} = \frac{2\pi R}{v_{\mathrm{rot}}}
= \frac{2\pi G M_{\mathrm{BH}} (\sin i)^3
|\sin\phi|^3}
{|v_{\mathrm{los}}|^3}~,
\end{equation}
where $M_{\mathrm{BH}}$, $v_{\mathrm{los}}$, and $i$ denote
the mass of the central black hole,
the line-of-sight velocity of the orbital motion,
and the inclination angle, respectively,
and $\phi$ is the azimuthal angle of the emitting region
in the disk plane, defined such that the absolute
line-of-sight velocity is maximal at
$\phi=90^{\circ}$ or $270^{\circ}$.
Using the line-of-sight velocity $v_{\mathrm{los}}$
estimated from the separation between the central wavelengths of the
blue and red Gaussian components obtained
from the three-Gaussian fitting (Table~\ref{tab:fit-params}),
and adopting $M_{\mathrm{BH}} = 3.4^{+0.4}_{-0.4}
\times 10^{7}\,M_{\odot}$
\citep{bentz2015} and
an inclination angle of $i = 45^{\circ}$,
we obtain a rotational timescale of
$\tau_{\mathrm{rot}} \approx 46$~yr
for $|\sin\phi|=1$.
Since $\tau_{\rm rot}\propto (\sin i)^3$,
adopting $i = 40^{\circ}$--$60^{\circ}$
would change the estimated rotational timescale by a factor of $0.75$--$1.8$.
If the local brightening in the disk-like BLR
responsible for the asymmetric shoulder peak
is not located perpendicular to the observer's line of sight
(i.e., $\phi\ne90^{\circ},270^{\circ}$),
the rotational velocity would be underestimated,
implying that the rotational timescale is shorter than that estimated above.
If we use the azimuthal angles of the blue hot-spot component
obtained from the disk-model fitting in Section~4.3,
$\phi_{\rm b}\approx133^{\circ}$, $141^{\circ}$, and $150^{\circ}$
for S1, S2, and S3, respectively,
we obtain rotational timescales of approximately
18, 11, and 5.6~yr, respectively,
while keeping the same $v_{\mathrm{los}}$ and inclination angle.

Alternatively, we can estimate the rotational timescale
from the radius of the blue hot-spot component
obtained from the disk-model fitting.
Assuming Keplerian rotation, 
the orbital period is
\begin{equation}
\tau_{\mathrm{rot}}
= 2\pi \sqrt{\frac{r_{\rm b}^3}{G M_{\mathrm{BH}}}}
= \frac{2\pi G M_{\mathrm{BH}}}{c^3}
\left(\frac{r_{\rm b}}{R_g}\right)^{3/2}~,
\end{equation}
where $R_g = G M_{\mathrm{BH}}/c^2$
is the gravitational radius.
Using the fitted radii in 
Table~\ref{table:disk_fit_params}
($r_{\rm b} \approx 3200$, $3200$, and $740\,R_g$
for S1, S2, and S3, respectively),
we obtain rotational timescales of approximately
6.2, 6.0, and 0.67~yr, respectively.
These estimates are shorter than those obtained
using the line-of-sight velocity 
from the three-Gaussian fitting.

A simple rotating-disk model predicts a systematic drift of the shoulder components
in wavelength on the rotational timescale.
However, no such systematic wavelength shift is found
in our $\sim$1-year monitoring data.
This can be explained by the duration of our observations being
much shorter than the rotational timescale.
This non-detection does not rule out profile variations
driven by disk rotation on longer timescales.
Indeed, gradual transitions in the asymmetry of broad 
emission-line profiles
between blue-skewed, nearly symmetric, and red-skewed shapes
have been reported in long-term monitoring data
spanning $\gtrsim 10$~yr \citep[][]{sergeev2001,shapovalova2010,chen2023}.
We note that the rotational timescale of approximately
0.67~yr estimated from $r_{\rm b}$ for S3
may be too short to account for the absence of
a systematic wavelength drift of the shoulder components
over the monitoring period.

As considered in Section~4.3,
the blue-shifted shoulder can be modeled by
a localized enhancement of the line emissivity
in the disk-like BLR.
The fitted azimuthal angle of the blue hot spot,
$\phi_{\rm b}$, increased from approximately
$133^{\circ}$ in S1 to $150^{\circ}$ in S3.
If this change of approximately $18^{\circ}$
over approximately 0.9~yr is attributed to rotation,
the corresponding rotational period is approximately
18~yr.
The Keplerian orbital periods estimated from
$r_{\rm b}$ in the preceding paragraph
are shorter than this estimate,
especially for S3.
Meanwhile, the fitted radius $r_{\rm b}$
decreased from approximately $3200\,R_g$
in S2 to $740\,R_g$ in S3,
indicating a much larger radial displacement
than the azimuthal one.
Adopting the local Keplerian orbital velocity
at $r=2000\,R_g$ as a characteristic velocity,
we estimate a dynamical timescale of approximately
0.6~yr for this radial displacement,
comparable to the interval of approximately 0.6~yr
between S2 and S3.
Thus, the azimuthal displacement of the blue hot spot
may be difficult to explain by simple Keplerian rotation
at the fitted radii $r_{\rm b}$,
whereas its radial displacement could occur
on the observed timescale through gas motion.
Alternatively, changes in the location of
the emissivity enhancement due to other mechanisms
could also account for both displacements.

The inner radius $r_{\rm in}$ of the axisymmetric
disk component also decreased from approximately
$1200\,R_g$ in S1 and S2 to $710\,R_g$ in S3.
As discussed in Section~4.3,
this change enhances the high-velocity wings
on both sides of the disk profile
and may partly account for the observed increase
in the flux blueward of the blue-shifted shoulder.
Adopting the local Keplerian orbital velocity
at $r=900\,R_g$ as a characteristic velocity,
we estimate a dynamical timescale of approximately
$0.07$~yr for this radial change,
shorter than the interval between S2 and S3.
The decrease in $r_{\rm in}$ could 
arise from radial motion
of the BLR gas clouds or from changes in
the H$\beta$ emissivity distribution
near the inner edge of the disk.
However, the physical mechanisms responsible 
for these changes in the blue hot-spot and 
axisymmetric disk components remain unclear.

\subsubsection{Implications for reverberation mapping}
Next, we consider the implications of the two-component picture
for reverberation mapping.
Reverberation responses were observed
across all velocity bins of the broad H$\beta$ emission,
indicating that dense spectroscopic monitoring
with high spectral resolution and high signal-to-noise ratios
provides a powerful means to investigate
the structure of a multi-component BLR using RM and VRRM.

Several previous studies performed velocity-resolved 
reverberation mapping analyses
for NGC~4151 \citep{de-rosa2018,li2022,feng2024},
but they reported different results.
In particular, combining the results of \citet{li2022} and \citet{feng2024},
the velocity--lag profiles constructed for
the individual observing seasons over five consecutive years 
show significant variations.
The reported profiles for the broad H$\beta$ line
changed from a double-peaked structure with a central dip,
to a bell-shaped profile suggestive of a virialized BLR,
to an increasing lag with velocity interpreted as an outflow signature,
and then back to a bell-shaped profile.
Considering the dynamical timescales,
such changes in the inferred BLR geometry and kinematics
on $\lesssim 1$-year timescales are difficult to explain
within a simple monolithic BLR framework.
\citet{feng2024} and \citet{li2024}
discussed that the observed velocity--lag profile variations
cannot be interpreted by any single mechanism,
and suggested that more complex geometries or kinematics
for the BLR may be required.
A similar temporal variation of velocity--lag profiles 
was also reported for other AGNs (NGC 3227, NGC 3516, and NGC 5548)
by \citet{de-rosa2018},
who suggested that the BLR structure is complex
and consists of multiple components.

Here we consider how velocity--lag profile variations
may arise within the two-component picture of the BLR.
Since the disk-like component exhibited a larger peak separation
in its double-peaked profile
than the velocity width of the central single-peaked component,
it was inferred to arise from a more compact region,
and their reverberation lags are expected to differ.
The amplitude of the reverberation response
relative to the continuum flux variation
may also differ between the two components.
In such a situation, the reverberation lag
measured from the total line emission
will lie between the characteristic lag times
of the two components,
depending on their relative flux contributions
and response amplitudes.
Because the fluxes, line profiles,
and their temporal variations differ between the two components,
the resulting velocity--lag profile is expected to reflect
a mixture of the responses from the two components,
and can vary with time on the timescales of the flux
and line-profile variations,
which are much shorter than the dynamical timescales.
Accordingly, 
the two-component BLR may explain
the observed temporal variations of the velocity--lag profiles
on timescales of $\lesssim 1$ year,
which are shorter than 
the expected dynamical timescale of the BLR.

Flux variations unrelated to reverberation
can introduce additional challenges
in lag-time measurements
and in the interpretation of rms spectra.
For example,
long-timescale decreasing trends of the emission-line flux
in the [$-2390:-1434$] and [$-3346:-2390$] $\mathrm{km\,s^{-1}}$ bins during S2
appear to dominate over the reverberation response.
In such situations,
it becomes difficult to measure the reverberation lag
precisely due to the reduced correlation
between the emission-line and continuum flux variations.

In addition,
unrelated features present in the continuum
and emission-line light curves
may occasionally be misidentified as 
apparent reverberation signals,
leading to biased lag measurements.
As presented in Section~\ref{sec:result_rms},
the long-timescale flux variation associated with
the line-profile variation made a significant contribution
to the rms spectrum.
As a result, 
the observed rms spectrum did not necessarily
represent the rms line profile intrinsic to 
the reverberation response.
The reverberation mass of the central black hole,
which is estimated from the virial product
$(c\tau)(\Delta v)^{2}$ using the reverberation lag $\tau$
and the line width $\Delta v$ usually measured
from the rms spectrum,
may be affected through both the lag and 
the rms line profile
by flux variations unrelated to reverberation.

NGC 4151 is also known to have exhibited changing-look behavior in the past, with spectral-type transitions between Seyfert 1 and Seyfert 2 \citep[e.g.,][]{1984MNRAS.211P..33P,1991PASJ...43L...1A,2008A&A...486...99S,feng2024}, accompanied by long-term variability of the broad Balmer-line fluxes and profiles \citep{shapovalova2010}.
Large changes in broad-line profiles are also seen in other changing-look AGNs.
For example, IRAS 23226$-$3843 successively showed asymmetric single-peaked,
double-peaked, and symmetric single-peaked broad Balmer-line profiles over
the past 25 years, in addition to transitions between Seyfert 1 and
Seyfert 1.9/2 states \citep{2026A&A...707A..46K}.
These considerations suggest that,
in order to investigate the geometry and dynamics
of a multi-component BLR using RM and VRRM,
a careful decomposition into the individual BLR components,
together with accounting for the effects of flux variations
unrelated to the reverberation response, may be required.

\begin{figure*}[htbp]
  \centering
  \includegraphics[width=1.0\linewidth]{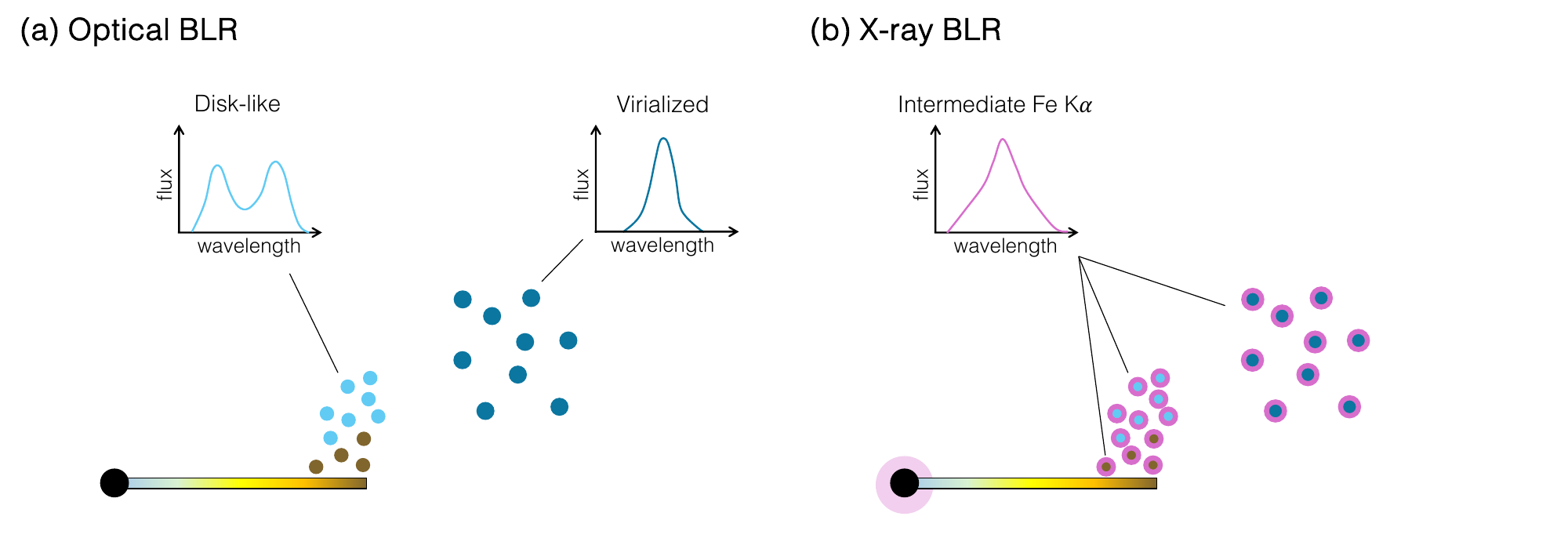}
  \caption{
  Schematic illustration of the two-component picture of the optical BLR (left panel)
and its relation to the X-ray BLR (right panel).
The central black hole and the accretion disk are shown for reference.
In the left panel, the outer photoionized gas clouds
(colored dark cyan) with virialized motion produce
a central single-peaked broad H$\beta$ line profile,
whereas the inner photoionized gas clouds
(colored light cyan) with disk-like rotational motion
produce the double-peaked component.
In the right panel, these photoionized gas clouds,
as well as the gas clouds in the launching phase
within the FRADO framework, which are not photoionized
(colored brown), contribute to the intermediate component
of the neutral Fe~K$\alpha$ emission. The regions contributing to the neutral Fe~K$\alpha$ emission
are highlighted by a thick purple outline, and the primary X-ray emitting hot corona is illustrated near the SMBH (colored light purple) for reference.
  }
  \label{fig:oxblr}
\end{figure*}

\subsection{X-ray and optical BLRs}
Finally, we discuss the implications of our results
for the optical BLR of NGC~4151
on the origin of the X-ray Fe~K$\alpha$ emission.
\citet{xrism2024} analyzed X-ray spectra
from the first two observations with XRISM/Resolve.
They decomposed the neutral Fe~K$\alpha$ emission
into three components: narrow, intermediate, and broad,
and concluded that the intermediate component is
associated with the innermost optical BLR.

Figure~\ref{fig:Hb_mean_rms_time_resolve} also shows the Fe~K$\alpha$ profiles
from the five XRISM PV observations analyzed by
Zhao et al.\ (submitted),
plotted on the same velocity scale as the broad H$\beta$ profiles
after subtraction of the continuum and narrow Fe~K$\alpha$ components.
The inset shows an example of their profile fitting,
in which the Fe~K$\alpha$ profile was modeled using
the three Gaussian components derived from the broad H$\beta$ line,
together with additional narrow Fe~K$\alpha_1$ and Fe~K$\alpha_2$
components, likely originating from the dust torus.
The centroid velocities and widths of the three broad components
were fixed to those derived from the broad H$\beta$ profiles,
while their normalizations were allowed to vary.
The Fe~K$\alpha$ profiles were well reproduced with this model,
suggesting that their overall velocity extent is comparable
to that of the broad H$\beta$ line and that the X-ray and optical
broad-line emission likely arises from geometrically and dynamically
closely related regions.
At the same time, the relative fluxes of the central, blue-shifted,
and red-shifted components differ between the H$\beta$
and Fe~K$\alpha$ profiles, resulting in differences
in their profile shapes.
It is worth noting that
the overall width of the broad H$\beta$ line
was largely determined by the double-peaked, disk-like component.
This suggests that the X-ray BLR should be
compared and discussed with the disk-like BLR component.

Assuming a geometrically thin, flat disk 
for the disk-like BLR component,
its covering factor with respect to the central X-ray source
would, however, be expected to be small,
which could make it difficult to produce
a strong Fe~K$\alpha$ emission line.
Disk-like BLR structures with substantial vertical extension
above the disk plane,
such as inflated disk geometries
\citep[e.g.,][]{2018MNRAS.474.1970B}
or disk-wind scenarios
\citep[e.g.,][]{Elitzur2014,czerny2011},
may provide a larger covering factor
while preserving disk-like rotation.
Among such models, we discuss the Failed Radiatively Accelerated Dusty Outflow
(FRADO) model \citep[][]{czerny2011,czerny2017}
as an illustrative example for exploring
the connection between the optical and X-ray BLRs.

The FRADO model was originally proposed to explain
low-ionization BLRs,
such as those responsible for Balmer emission lines.
In this model, at the outer radii of the accretion disk
where the disk atmosphere temperature falls below
the dust sublimation temperature,
dusty gas clouds can be lifted vertically from the disk surface
by radiation pressure from the local disk emission,
owing to the high opacity of dust grains.
As the gas clouds are launched above the disk,
they are increasingly irradiated by ionizing photons
from the inner accretion disk,
leading to photoionization and the production of emission lines.
The same irradiation can also drive an outward motion 
of the dusty gas and cause the dust grains to sublimate.
Once the dust is destroyed 
and the radiation pressure becomes ineffective,
the gas clouds subsequently fall back
toward the accretion disk.
Because the gas clouds preserve the rotational motion
of the accretion disk throughout this process,
double-peaked line profiles can be naturally explained.
Recent studies have shown that
a wide variety of line-profile shapes,
ranging from double-peaked to single-peaked profiles,
can be reproduced within the FRADO framework
by varying physical parameters
\citep[e.g.,][]{naddaf2025,wu2025}.

Because both neutral and low-ionization gas
can reprocess the Fe~K$\alpha$ emission at 6.4~keV,
not only the ionized gas clouds high above the accretion disk
but also the gas clouds in the launching phase,
which may be still neutral or only partially ionized
within the FRADO framework,
can contribute to the Fe~K$\alpha$ emission flux.
Figure~\ref{fig:oxblr}(b) shows
a schematic illustration of the X-ray BLR,
based on the two-component picture of the optical BLR and interpreting the disk-like component
within the FRADO framework.
In the following discussion, we first address
the line widths of the broad H$\beta$
and Fe~K$\alpha$ emission lines,
and then discuss the implications
for the covering factor of the Fe~K$\alpha$–emitting gas.

First, both the ionized gas clouds and
the gas clouds in the launching phase
preserve the same rotational motion
as the accretion disk at the launching radius.
Therefore, the overall width of the broad H$\beta$ line,
as determined by the double-peaked profile,
is expected to agree with that of the Fe~K$\alpha$ emission.

Next, considering the geometry of the vertically extended
gas clouds in the FRADO framework,
the covering factor relevant for the Fe~K$\alpha$ emission
is expected to be larger than that of a geometrically thin,
flat disk.
Moreover, gas clouds in the launching phase can additionally
contribute to the Fe~K$\alpha$ emission,
so that the effective covering factor for the X-ray BLR
can be larger than that for the optical broad-line emission,
which has been conventionally and rather roughly estimated
to be $\sim 0.1$ from the equivalent width of Ly$\alpha$
\citep[][]{peterson1997}.
This may explain relatively strong Fe~K$\alpha$ emission
from the X-ray BLR.

These discussions remain largely qualitative
and somewhat speculative at present.
Direct comparisons of the high-resolution spectral profiles
and variability of the Fe~K$\alpha$ line observed with XRISM/Resolve
and those of the optical broad emission lines
are important for resolving the relation between
the X-ray and optical BLRs.
More quantitative studies of the mass distribution,
dynamics, and ionization structure of BLR gas clouds
within the FRADO and other BLR models
are also important.

\section{CONCLUSION}
We carried out optical spectroscopic monitoring of NGC~4151, coordinated with XRISM observations, to investigate the structure of the broad-line region and its connection to the X-ray BLR.

The broad H$\beta$ emission line in NGC~4151
exhibited an asymmetric profile consisting of
a central symmetric peak and blue- and red-shifted shoulder features.
Flux variations consistent with a reverberation response
were observed across the entire line profile.
In addition, the emission-line profile varied
on timescales of months to a year,
most prominently in the blue-shifted shoulder.

We consider a two-component picture of the BLR,
in which the broad H$\beta$ emission arises from
a central peak associated with a virialized gas region
and a double-peaked component originating from
a more compact disk-like structure.
A disk model with two localized emissivity enhancements
can reproduce the main features of
the broad H$\beta$ profiles and their long-term evolution
from S1 to S3.
Within this picture, the long-term variability
observed in the blue-shifted shoulder
could arise from gas motion and/or changes
in the emissivity distribution
within the disk-like BLR.
The combined effects of the reverberation responses
from the two components and the long-term profile variation
may complicate the interpretation of
reverberation lags and rms spectra.

Finally, we examined whether the disk-like component
of the optical BLR can account for
the intermediate Fe~K$\alpha$ emission
associated with the X-ray BLR,
adopting the FRADO model as a working hypothesis.
The Fe~K$\alpha$ emission could arise from
gas clouds in the early launching phase of a disk wind,
prior to significant photoionization by the central UV radiation,
providing the observed line width
and an increased effective covering factor.

This study demonstrates that spectroscopic monitoring
of broad emission lines with sufficiently high spectral resolution
and signal-to-noise ratio can reveal the multi-component nature of the BLR
and different origins of flux variability.
When combined with the unique constraints provided by
high energy-resolution spectroscopy of the Fe~K$\alpha$ line
with XRISM/Resolve,
such observations may represent an important step toward
a better understanding of the connection
between the optical BLR and the X-ray BLR and their origins.


\begin{acknowledgments}
We thank the staff at the Okayama Observatory
and the Nishi-Harima Astronomical Observatory 
for their assistance in the monitoring observations.
We thank Hai-Cheng Feng for helpful discussions.
This research is partially supported by the Optical and Infrared Synergetic Telescopes for Education and Research (OISTER) program funded by the MEXT of Japan.
This research has made use of data from the ASAS-SN project, which is
supported by the Ohio State University and operated by the Ohio State
Astronomy Department.
NOIRLab IRAF is distributed by the Community Science and Data Center at NSF NOIRLab, which is managed by the Association of Universities for Research in Astronomy (AURA) under a cooperative agreement with the U.S. National Science Foundation.
This research has made use of the NASA/IPAC Extragalactic Database, which is funded by the National Aeronautics and Space Administration and operated by the California Institute of Technology.
This work has been supported by JSPS KAKENHI
(Grant Nos. JP25H00660 and JP22K03683).
SM acknowledges support from 
the National Science and Technology Council of Taiwan 
(114-2811-M-001 -133 -MY2 and 114-2628-M-001 -006 -MY4).
During the preparation of this work, the authors used Codex and ChatGPT (OpenAI) to assist in writing analysis and plotting code, as well as in drafting and editing the text of the manuscript.
\end{acknowledgments}

\vspace{5mm}
\facilities{OAO:Seimei(KOOLS-IFU), 
NHAO:2.0 m (MALLS), ASAS-SN, NED, XRISM}


\software{IRAF \citep{tody1986,tody1993,fitzpatrick2025},  
astropy \citep{astropy2013,astropy2018},
emcee \citep{2013PASP..125..306F}.}

\appendix
\section{Posterior Distributions of the Disk-Model Fitting}

\begin{figure*}[b]
\centering
\includegraphics[width=0.9\textwidth]{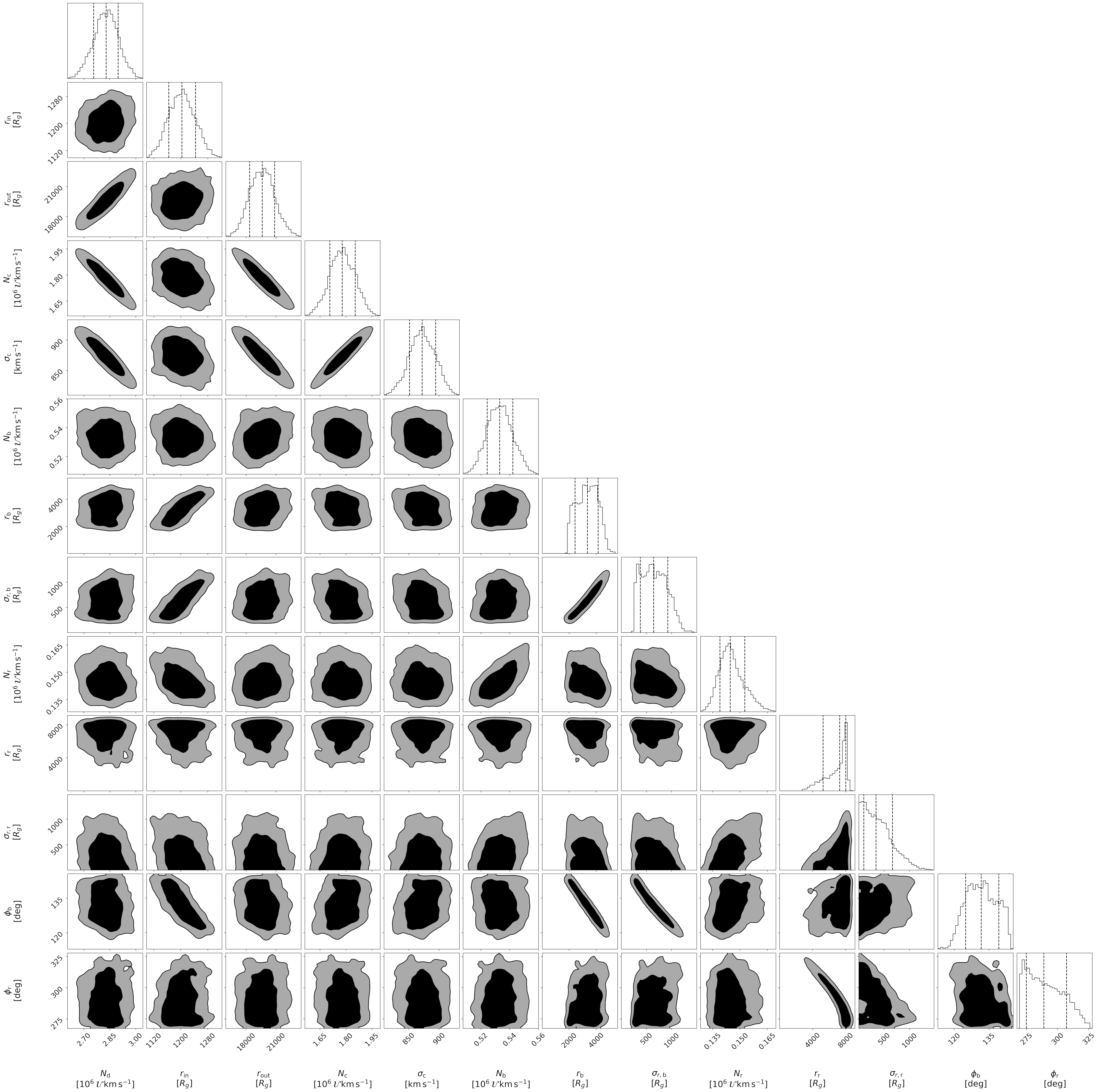}
\caption{
Posterior distributions of the disk-model parameters for S1.
The diagonal panels show the marginalized one-dimensional posterior
distributions, while the off-diagonal panels show the joint posterior
distributions and parameter correlations.
}
\label{fig:S1_disk_fit_corner}
\end{figure*}

\begin{figure*}[b]
\centering
\includegraphics[width=0.9\textwidth]{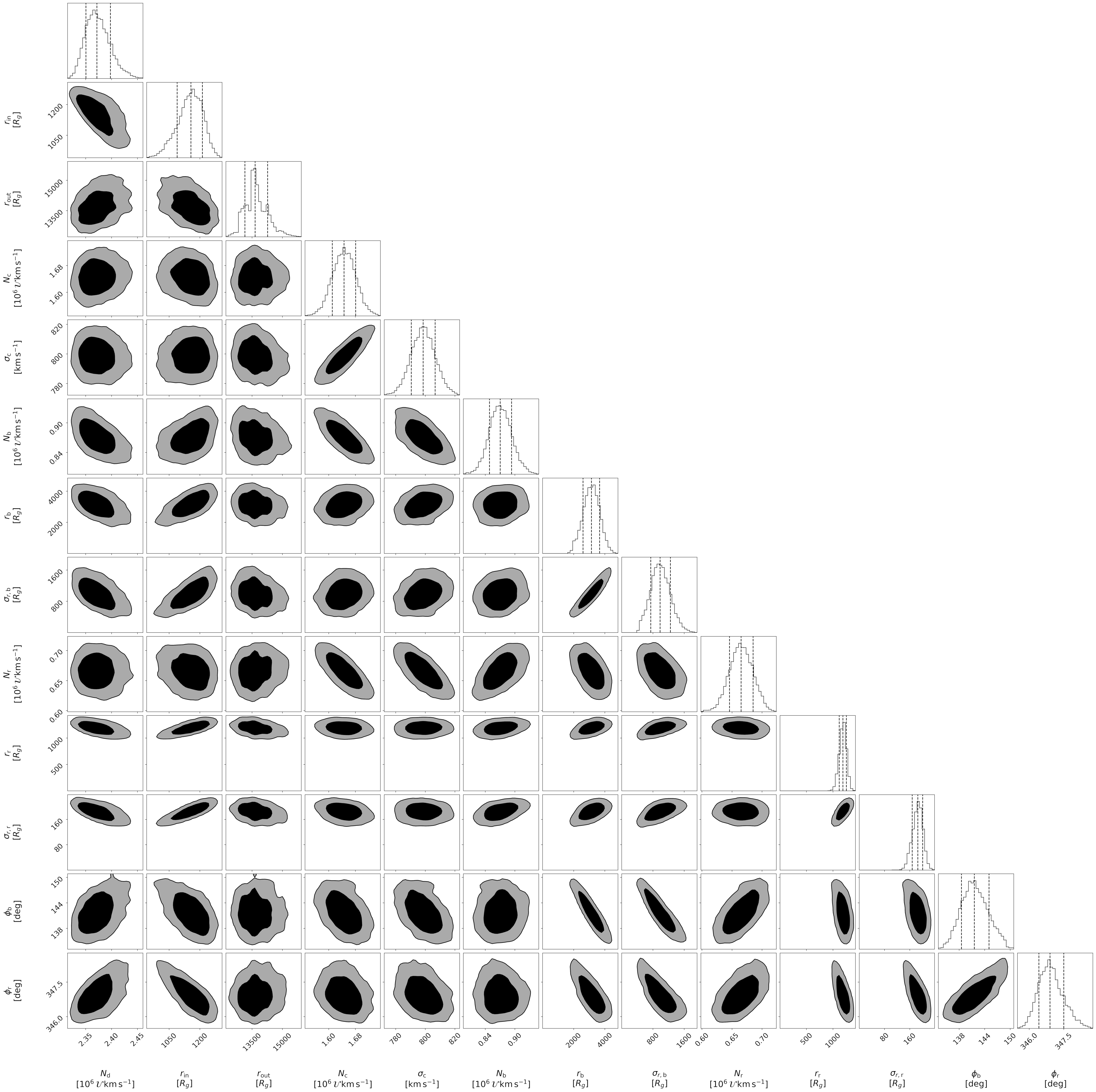}
\caption{
Posterior distributions of the disk-model parameters for S2.
}
\label{fig:S2_disk_fit_corner}
\end{figure*}

\begin{figure*}[b]
\centering
\includegraphics[width=0.9\textwidth]{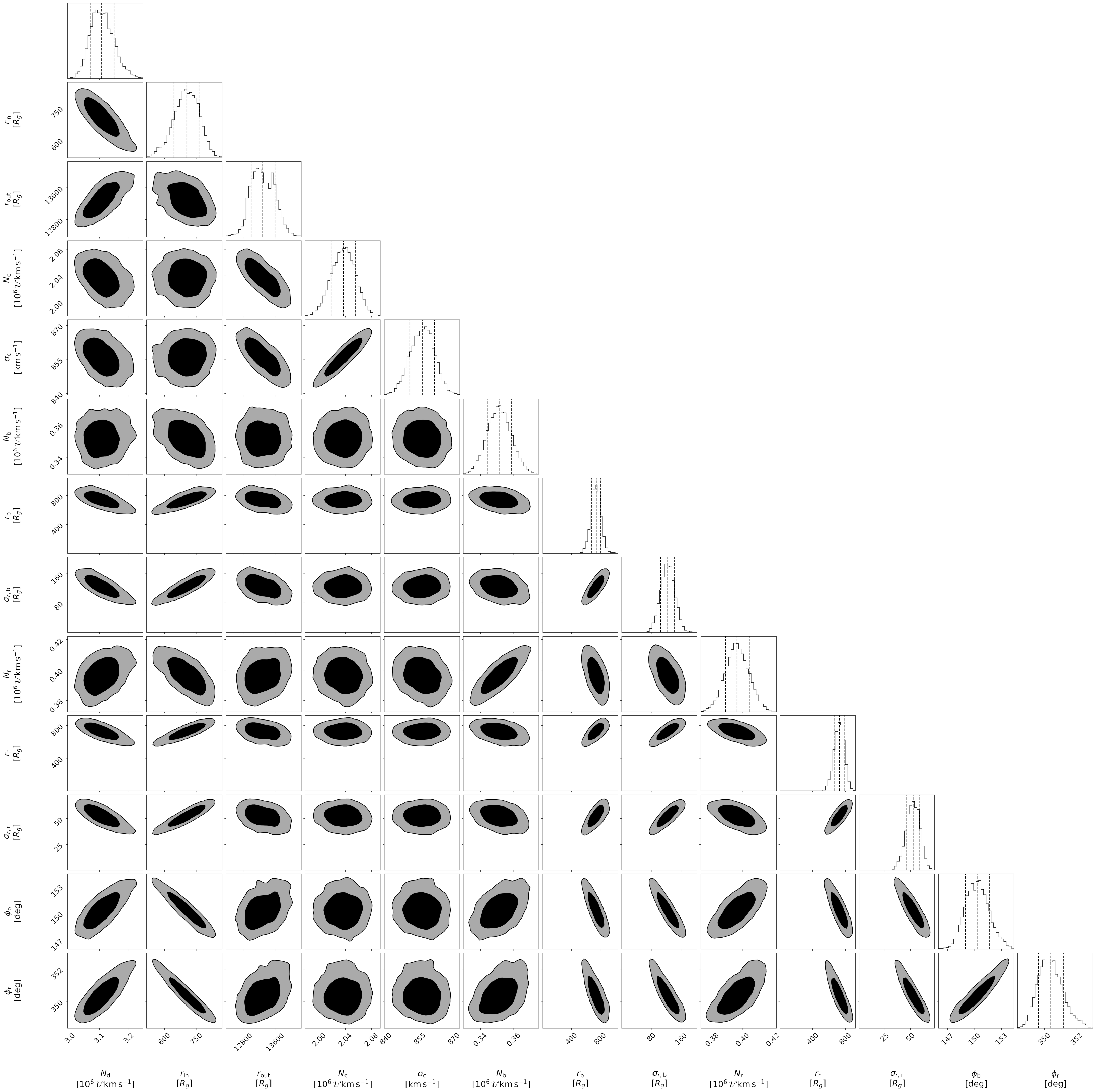}
\caption{
Posterior distributions of the disk-model parameters for S3.
}
\label{fig:S3_disk_fit_corner}
\end{figure*}

\clearpage
\bibliography{sample7}{}
\bibliographystyle{aasjournalv7}



\end{document}